\documentclass[aps,prb,onecolumn,10pt,superscriptaddress,nofootinbib]{revtex4-2}

\usepackage[T1]{fontenc}
\usepackage{lmodern}
\usepackage{graphicx}
\usepackage{amsmath,amssymb}
\usepackage{newunicodechar}
\usepackage[colorlinks=true,linkcolor=blue,citecolor=blue,urlcolor=blue]{hyperref}

\newunicodechar{ν}{\ensuremath{\nu}}
\newunicodechar{β}{\ensuremath{\beta}}
\newunicodechar{Γ}{\ensuremath{\Gamma}}
\newunicodechar{ρ}{\ensuremath{\rho}}
\newunicodechar{σ}{\ensuremath{\sigma}}
\newunicodechar{α}{\ensuremath{\alpha}}
\newunicodechar{Λ}{\ensuremath{\Lambda}}
\newunicodechar{ϵ}{\ensuremath{\epsilon}}
\newunicodechar{∞}{\ensuremath{\infty}}
\newunicodechar{≈}{\ensuremath{\approx}}
\newunicodechar{−}{\ensuremath{-}}
\newunicodechar{′}{\ensuremath{'}}
\newunicodechar{π}{\ensuremath{\pi}}
\newunicodechar{≥}{\ensuremath{\geq}}
\newunicodechar{ħ}{\ensuremath{\hslash}}
\newunicodechar{²}{\ensuremath{^{2}}}

\begin{document}

\title{Compact-support reciprocal-space measures from a \texorpdfstring{$d$}{d}-deformed uncertainty principle: finite van Hove cusps at fixed band structure}

\author{Kleber Carlos Mundim}
\email{kcm@ueg.br}
\affiliation{Grupo de Química Teórica e Estrutural de Anápolis, Universidade Estadual de Goiás, Anápolis, Brazil}

\date{\today}

\begin{abstract}
We introduce a \(d\)-deformed reciprocal-space measure, \(J_{d}(\mathbf{k}) = (1 - |\mathbf{k}|^{2}/k_{c}^{2})^{1/|d|}\), motivated by a \(d\)-deformed generalized uncertainty principle, as an effective and phenomenological way of encoding Brillouin-zone confinement without modifying the band Hamiltonian. For negative deformation parameter \(d\) the measure has exact compact support, which can be calibrated to the Brillouin-zone boundary. The deformed density of states factorizes as \(g_{d}(E) = \langle J_{d}\rangle_{E}g_{0}(E)\), so that van Hove singularities keep their energies while their spectral weight is redistributed. For a saddle point pinned to the compact-support boundary, as at the X point of the square lattice for the calibration \(k_{c} = \pi/a\), the logarithmic divergence is replaced by a finite value approached through a power-law cusp, \(|g_{d}(E) - g_{d}(E_{VH})| \propto |E - E_{VH}|^{\nu/2}\) with \(\nu = 1/|d|\). The amplitudes of the two branches have the universal ratio \(\rho = \cos(\pi\nu/2)\), which changes sign at \(|d| = 1\) and provides a scanning-tunnelling-spectroscopy test that does not require absolute calibration. For \(\nu > 2\) the cusp becomes subleading to an analytic term but does not disappear. These results hold for any measure that vanishes as a power of the distance to the boundary and are confirmed by exact lattice integration. We also discuss graphene, anisotropy and strain-split van Hove peaks, the comparison with higher-order van Hove singularities, and a parameter-identification protocol. Finally, we identify a microscopic realisation with \(\nu = 2\): the local density of states at tip positions where symmetry forces the zone-boundary Bloch states to vanish.
\end{abstract}

\maketitle

\section{Introduction}
The Brillouin zone is generally introduced as a consequence of translational symmetry: crystal momentum is defined modulo a reciprocal lattice vector, \(\mathbf{k \sim k + G}\), and all single-particle Bloch states can be represented within a primitive cell of reciprocal space~\cite{ref1,ref2}. In this conventional formulation, the geometry of reciprocal space enters through the lattice, while the spectral information enters through the Hamiltonian \(H(\mathbf{k})\). Band extrema, Dirac points, saddle points and van Hove singularities are then regarded as properties of the dispersion relation \(E_{n}(\mathbf{k})\)~\cite{ref3,ref4,ref5,ref6}.

The present work investigates whether there exists an additional, mathematically controlled way of encoding confinement in reciprocal space: not by altering \(H(\mathbf{k})\), nor by modifying the crystallographic equivalence \(\mathbf{k \sim k + G}\), but rather by deforming the phase-space measure used for counting states. This question is motivated by generalised uncertainty principle (GUP) models~\cite{ref7,ref8,ref9,ref10,ref11} and by d-deformed exponential functions, introduced in chemical kinetics~\cite{ref12} and closely related to the deformed exponentials of generalised statistical mechanics~\cite{ref13,ref14}. Here the GUP structure is treated as a generator of an effective measure in reciprocal space, rather than as a claim that quantum-gravity effects at the Planck scale operate on length scales typical of crystals.

This distinction is essential for condensed matter physics. The natural microscopic scales in solids are ångströms, nanometres and electron-volts, whereas fundamental GUP scenarios are, in general, associated with extremely small lengths. Therefore, a direct identification between the fundamental minimum length of quantum gravity and the conventional physics of the Brillouin zone would be physically unjustified. The proposal developed here is, instead, phenomenological and geometric: the \emph{d}-GUP provides a family, parametrized by a single value, of compact or smooth measures, whose support can be calibrated to coincide with the finite domain already imposed by the periodicity of the lattice.

The conceptual shift is as follows. In standard band theory, the finite Brillouin zone is normally treated as a kinematic domain, while all experimentally relevant spectral structure is attributed to \(E_{n}\left( \mathbf{k} \right)\) and to the matrix elements. Here, we introduce an intermediate layer: a measure field in reciprocal space, \(J_{d}\left( \mathbf{k} \right)\). This field does not replace the Hamiltonian; it reweights the available states within the Brillouin zone and therefore modifies the spectral densities without shifting the critical points determined by the dispersion. The resulting paradigm may be termed as confinement by measure in reciprocal space.

This paradigm offers three advantages. First, it clearly separates the roles of the Hamiltonian, of the lattice periodicity and of the measure. Second, for \(d < 0\), it generates a compact support without the need to introduce, artificially, a discontinuous hard barrier. Third, in anisotropic systems, it naturally produces direction-dependent spectral weights, making the theoretical framework relevant to cases involving strain, reduced symmetry, moiré systems~\cite{ref15,ref16} and other situations in which different regions of the Brillouin zone may contribute unequally to the observable spectra.

The most direct observable consequence concerns the density of states (DOS). If the deformation enters the model only through a positive measure factor \(J_{d}\left( \mathbf{k} \right)\), then

\begin{equation}
g_{d}(E) = \sum_{n}^{}{\int_{BZ}^{}\frac{d^{D}k}{(2\pi)^{D}}}\, J_{d}\left( \mathbf{k} \right)\,\delta\left\lbrack E - E_{n}\left( \mathbf{k} \right) \right\rbrack.
\label{eq:1}
\end{equation}

When compared with the conventional DOS,

\begin{equation}
g_{0}(E) = \sum_{n}^{}{\int_{BZ}^{}\frac{d^{D}k}{(2\pi)^{D}}}\,\delta\left\lbrack E - E_{n}\left( \mathbf{k} \right) \right\rbrack,
\label{eq:2}
\end{equation}

the deformation appears as an average over the constant-energy shell,

\begin{equation}
g_{d}(E) = \langle J_{d}\rangle_{E}g_{0}(E).
\label{eq:3}
\end{equation}

Equation~\eqref{eq:3} is an exact identity: it defines \(\langle J_{d}\rangle_{E}\) as the \(J_{d}\)-weighted average over the constant-energy shell. It nevertheless organises the rest of the paper. It shows that the deformation does not alter the energies of van Hove singularities but redistributes their weight. Nontrivial physics appears when a saddle point lies on the boundary of the compact support, where \(J_{d}\) vanishes on the same level set as \(|\nabla_{\mathbf{k}}E|\): there the shell average develops a universal non-analytic line shape (Sec.~V), which is the main result of this work. Because the band structure remains conventional, changes of spectral line shapes at fixed dispersion can be interpreted as evidence for an effective reciprocal-space measure. A microscopic realization with \(\nu = 2\) exists: the local density of states at STS tip positions where symmetry forces the zone-boundary Bloch states to vanish (Sec.~VIII).

The paper is organised as follows. Section~II defines the d-deformed uncertainty structure and its compact-support regime, and discusses which properties of the resulting measure are essential and how its predictions compare with higher-order van Hove singularities; Sec.~II.C shows what the sector d ≥ 0 reproduces. Section~III introduces the reciprocal-space measure. Section~IV derives the density-of-states (DOS) factorization from the co-area formula. Section~V analyses van Hove singularities, including the line shape at saddle points pinned to the compact-support boundary. Section~VI addresses anisotropy and strain. Section~VII presents benchmarks for the square lattice and graphene. Section~VIII discusses experimental observables and parameter identification. Section~IX outlines limitations and open problems, and Sec.~X summarises the results.

\section{\texorpdfstring{$d$}{d}-deformed uncertainty structure and compact support}
\subsection{\texorpdfstring{$d$}{d}-deformed uncertainty relation}
We begin from the d-deformed exponential

\begin{equation}
\exp_{d}(q) = (1 + dq)^{1/d},
\label{eq:4}
\end{equation}

with the limiting case

\begin{equation}
\lim_{d \rightarrow 0}\exp_{d}(q) = e^{q}.
\label{eq:5}
\end{equation}

We propose the following d-deformed uncertainty relation as the central phenomenological ansatz of this work (Fig.~\ref{fig:1}):

\begin{figure}[tb]
\centering
\includegraphics[width=\linewidth]{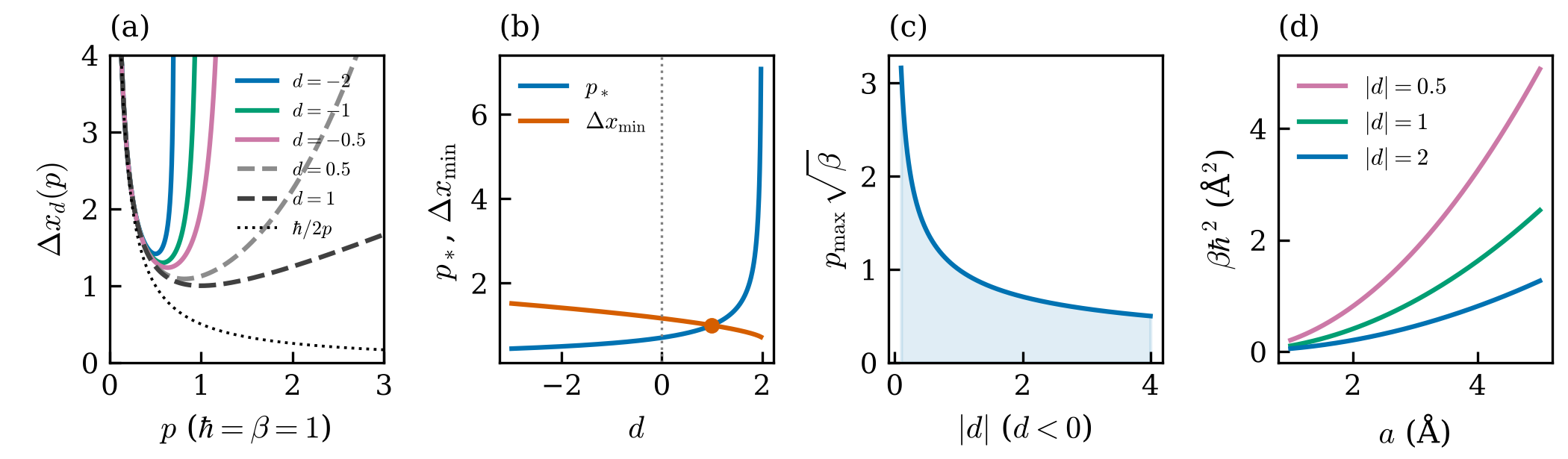}
\caption{d-deformed uncertainty relation, Eq.~\eqref{eq:7}, in units \(\hslash = \beta = 1\). (a) \(\Delta x_{d}(p)\) for several values of d, compared with the Heisenberg limit \(\hslash/2p\); for \(d < 0\) the uncertainty diverges at \(p_{\max}\). (b) Position \(p_{*}\) of the minimum and minimal uncertainty \(\Delta x_{\min}\) versus d, Eqs.~\eqref{eq:11} and \eqref{eq:12}; the dot marks the quadratic GUP, \(\Delta x_{\min} = \hslash\sqrt{\beta}\) at \(d = 1\). (c) Maximum momentum \(p_{\max} = (|d|\beta)^{- 1/2}\) for \(d < 0\), Eq.~\eqref{eq:9}. (d) Calibration of β to the Brillouin-zone boundary, Eq.~\eqref{eq:14}, versus lattice constant.}
\label{fig:1}
\end{figure}

\begin{equation}
\Delta x\,\Delta p \geq \frac{\hslash}{2}\exp_{d}\left\lbrack \beta(\Delta p)^{2} \right\rbrack.
\label{eq:6}
\end{equation}

Equivalently, setting \(p = \Delta p\),

\begin{equation}
\Delta x_{d}(p) = \frac{\hslash}{2p}\left( 1 + d\beta p^{2} \right)^{1/d}.
\label{eq:7}
\end{equation}

For \(d < 1\), Eq.~\eqref{eq:6} is not an independent assumption but a consequence of the commutator \(\lbrack x,p\rbrack = i\hslash\Omega_{d}(p)\). The Robertson inequality gives \(\Delta x\Delta p \geq \frac{\hslash}{2}\left\langle \Omega_{d}(p) \right\rangle\). Since \(f(u) = \exp_{d}(\beta u)\) satisfies \(f' > 0\) and \(f'' = \beta^{2}(1 - d)(1 + d\beta u)^{(\frac{1}{d} - 2)} > 0\) for \(d < 1\), Jensen's inequality yields \(\left\langle \Omega_{d}(p) \right\rangle \geq f\left( \left\langle \ p^{2} \right\rangle \right) \geq f\lbrack(\Delta p)^{2}\rbrack\), which is Eq.~\eqref{eq:6}. For \(d = 1\) the bound reduces to the Kempf--Mangano--Mann relation, whereas for \(1 < d < 2\) Eq.~\eqref{eq:6} is not implied by the commutator. Because Jensen's inequality is strict unless \(p^{2}\) is sharp, Eq.~\eqref{eq:12} is a lower bound on the minimal position uncertainty and not necessarily its attained value.

The parameter \(\beta\) has dimensions of inverse momentum squared and fixes the physical scale of the deformation. The parameter \(d\) is dimensionless and controls the type of confinement (Table~\ref{tab:I}). For \(d = 1\), one recovers the usual quadratic GUP form. For \(d \rightarrow 0\), the deformation becomes exponential. For \(d < 0\), the expression is real only if

\begin{table}[tb]
\caption{Regimes of the deformation parameter \(d\) in Eq.~\eqref{eq:7} and their roles.}
\label{tab:I}
\begin{ruledtabular}
\begin{tabular}{p{2.0cm}p{6.6cm}p{2.6cm}p{4.0cm}}
Regime & Behaviour & Support & Role \\
\hline
\(d \geq 2\) & \(\Delta x_{d}(p)\) monotonic, no \(p_{*}\) (\(d = 2\): infimum \(\hslash(\beta/2)^{1/2}\), reached only as \(p \rightarrow \infty\); \(d > 2\): \(\Delta x_{d} \rightarrow 0\)) & unbounded & outside the model \\
\(0 < d < 2\) & \(p_{*} = [\beta(2 - d)]^{-1/2}\), \(\Delta x_{\min} > 0\) & unbounded & GUP minimal length \\
\(d = 1\) & \(\Delta x_{\min} = \hslash\sqrt{\beta}\) & unbounded & quadratic GUP~\cite{ref8} \\
\(d \rightarrow 0\) & \(\exp_{d} \rightarrow \exp\), \(\Delta x_{\min} \rightarrow \hslash\sqrt{2e\beta}/2\) & unbounded & exponential GUP \\
\(d < 0\) & \(p_{\max} = (|d|\beta)^{-1/2}\), \(p_{*} < p_{\max}\) & compact, \(x \in [0,1)\) & Brillouin-zone confinement (Secs.~III--VIII) \\
\end{tabular}
\end{ruledtabular}
\end{table}

\begin{equation}
1 - |d|\beta p^{2} > 0,
\label{eq:8}
\end{equation}

so that

\begin{equation}
p < p_{\max} = \frac{1}{\sqrt{|d|\beta}}.
\label{eq:9}
\end{equation}

Thus, the negative-d sector generates a maximum admissible momentum scale. This is the mathematical feature that makes the construction useful for reciprocal-space confinement.

The minimum of \(\Delta x_{d}(p)\) is obtained from

\begin{equation}
\frac{d}{dp}\ln\Delta x_{d}(p) = - \frac{1}{p} + \frac{2\beta p}{1 + d\beta p^{2}} = 0,
\label{eq:10}
\end{equation}

which gives

\begin{equation}
p_{*} = \frac{1}{\sqrt{\beta(2 - d)}}
\label{eq:11}
\end{equation}

for \(d < 2\), and hence

\begin{equation}
\Delta x_{\min}(d,\beta) = \frac{\hslash\sqrt{\beta}}{2}\sqrt{2 - d}\left( \frac{2}{2 - d} \right)^{1/d}.
\label{eq:12}
\end{equation}

In a fundamental GUP interpretation, \(\Delta x_{\min}\) would be associated with a minimal length. In the present condensed-matter interpretation, however, this formula is not used to infer a Planck-scale length. It is used to define an effective deformation scale that can be matched to a reciprocal-space cutoff already present because of lattice periodicity.

For a one-dimensional crystal with lattice constant \(a\), the Brillouin-zone boundary is

\begin{equation}
|k| \leq k_{BZ} = \frac{\pi}{a}.
\label{eq:13}
\end{equation}

With \(p = \hslash k\), the condition \(p_{\max} = \hslash k_{BZ}\) yields

\begin{equation}
\beta = \frac{a^{2}}{|d|\pi^{2}\hslash^{2}}.
\label{eq:14}
\end{equation}

\begin{figure}[tb]
\centering
\includegraphics[width=\linewidth]{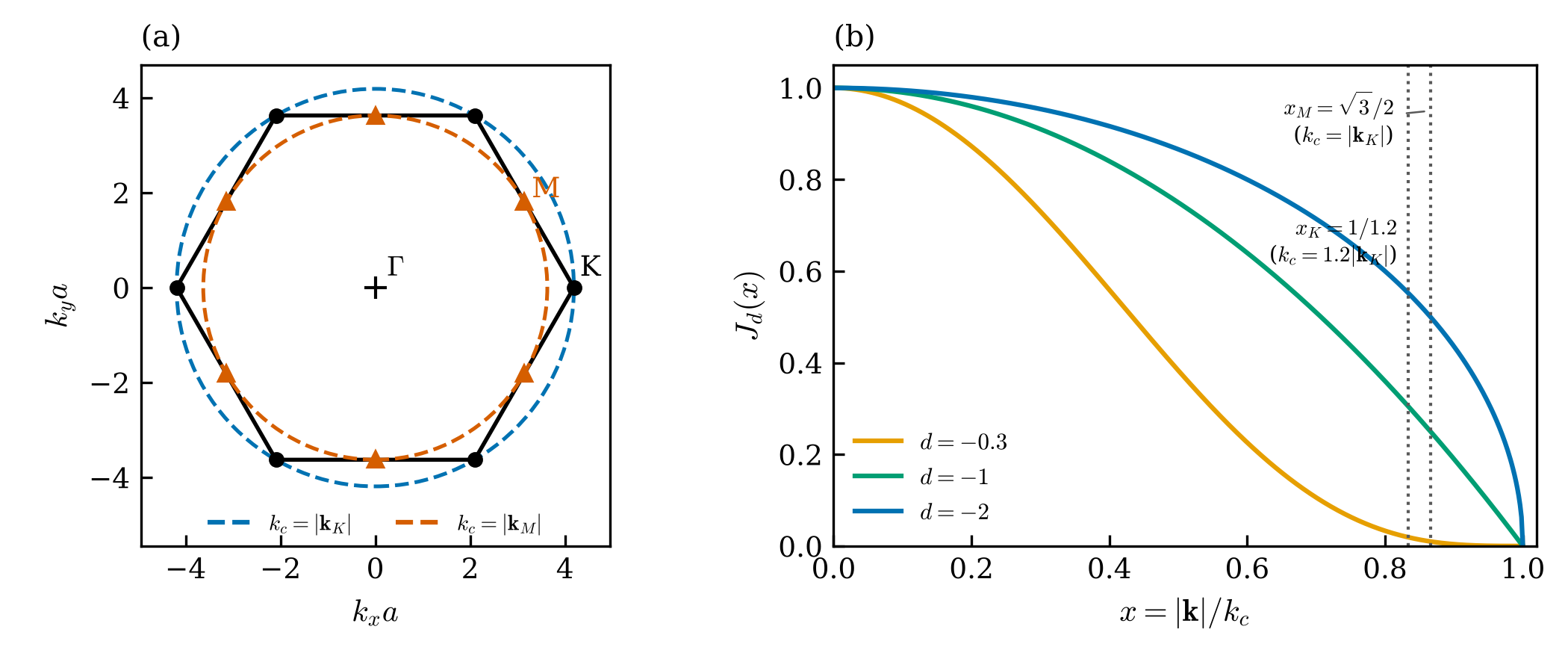}
\caption{Calibration of \(k_{c}\) for graphene. (a) Hexagonal Brillouin zone with the Dirac points K (dots), the saddle points M (triangles) and the support circles \(k_{c} = |\mathbf{k}_{K}| = 4\pi/(3a)\) and \(k_{c} = |\mathbf{k}_{M}| = 2\pi/(\sqrt{3}a)\). For \(k_{c} = |\mathbf{k}_{M}|\) the Dirac points lie outside the support. (b) \(J_{d}(x)\) for \(d = - 0.3\), \(- 1\) and \(- 2\), with the M point for \(k_{c} = |\mathbf{k}_{K}|\) and the K point for \(k_{c} = 1.2|\mathbf{k}_{K}|\).}
\label{fig:2}
\end{figure}

This relation should be read as a calibration condition (Fig.~\ref{fig:2} and Table~\ref{tab:II}). It does not imply that \(\beta\) is a universal constant. In a crystal, \(\beta\) is an effective parameter encoding the scale at which reciprocal-space support terminates.

\begin{table}[tb]
\caption{Calibration of the compact-support radius \(k_{c}\) for the benchmarks of Sec.~VII.}
\label{tab:II}
\begin{ruledtabular}
\begin{tabular}{p{3.6cm}p{2.0cm}p{2.4cm}p{7.0cm}}
System & \(k_{c}\) & Saddle point & Regime \\
\hline
Square lattice & \(\pi/a\) & \(x_{X} = 1\) & X boundary-pinned (Sec.~V.C); zone corners outside the support \\
Graphene, \(k_{c} = |\mathbf{k}_{M}|\) & \(2\pi/(\sqrt{3}a)\) & \(x_{M} = 1\) & M boundary-pinned, but Dirac points outside the support (\(x_{K} \approx 1.155\)): excluded \\
Graphene, \(k_{c} = |\mathbf{k}_{K}|\) & \(4\pi/(3a)\) & \(x_{M} = \sqrt{3}/2\) & M interior (Sec.~V.A); Dirac points pinned, \(g_{d} \propto |E|^{1 + \nu}\) \\
Graphene, \(k_{c} > |\mathbf{k}_{K}|\) & --- & \(x_{M} < \sqrt{3}/2\) & M and K interior; Dirac slope reduced by \(J_{d}(x_{K})\) \\
\end{tabular}
\end{ruledtabular}
\end{table}

\subsection{Which properties of the \texorpdfstring{$d$}{d}-deformed family matter?}
\begin{figure}[tb]
\centering
\includegraphics[width=\linewidth]{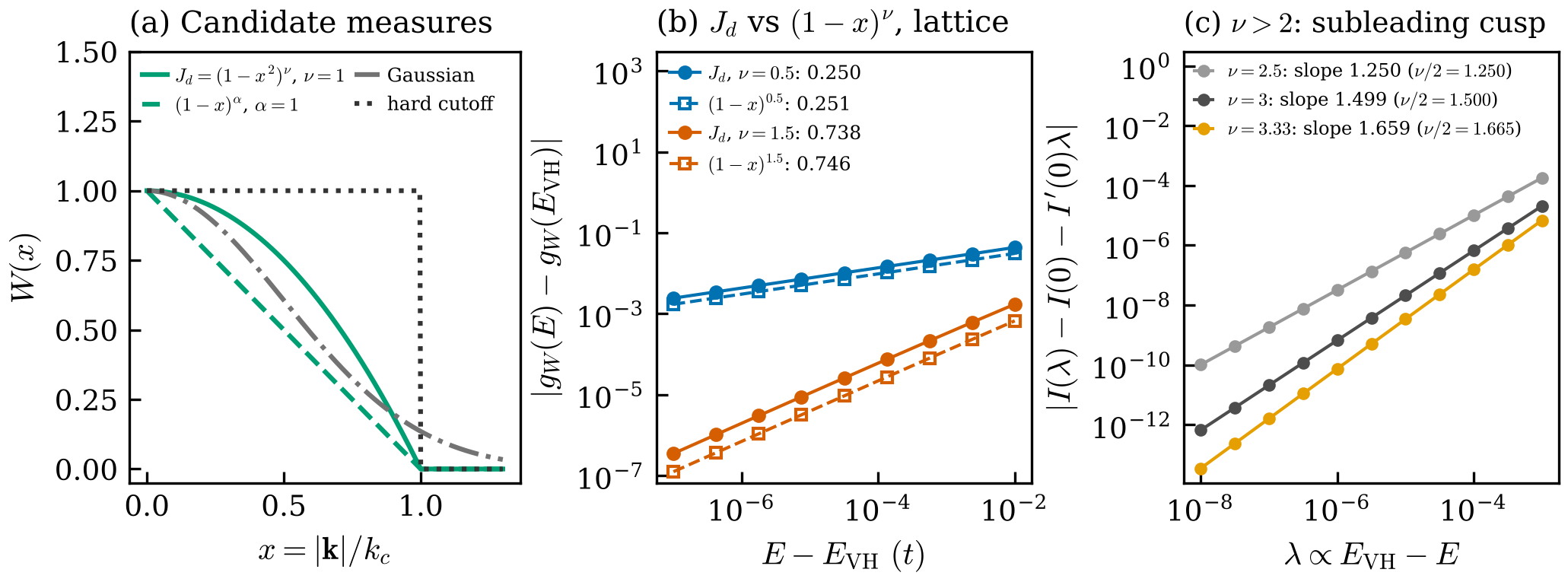}
\caption{Generality of the boundary-pinned line shape. (a) Candidate measures: \(J_{d} = (1 - x^{2})^{\nu}\) and \((1 - x)^{\alpha}\) (compact, with a power-law zero at the boundary), a Gaussian (non-compact) and a hard cutoff (compact, discontinuous). (b) Exact square-lattice DOS (\(k_{c} = \pi/a\), no broadening): \(|g_{W}(E) - g_{W}(E_{VH})|\) on the principal branch for \(J_{d}\) (filled) and \((1 - x)^{\nu}\) (open) with \(\nu = 1/2\) and 3/2; the fitted exponents (legend, fits over \(10^{- 7}\)--\(10^{- 2}t\), where the corrections of Eq.~\eqref{eq:34} are still visible) agree with each other and with \(\nu/2\) within these corrections. (c) For \(\nu > 2\) the non-analytic remainder \(|I(\lambda) - I(0) - I'(0)\lambda|\) of the local integral, Eq.~\eqref{eq:16}, scales as \(\lambda^{\nu/2}\): the cusp becomes subleading but does not disappear.}
\label{fig:3}
\end{figure}

The framework of Sec.~II relies on the one-parameter family \(J_{d}(x) = (1 - x^{2})^{\nu}\), \(\nu = 1/|d|\). It is natural to ask which of its properties are essential for the results of Secs.~IV and V, and which are specific to the d-deformed form. This section compares \(J_{d}\) with other momentum-space weights that could play a similar role (Fig.~\ref{fig:3}).

This question is not merely academic. Several earlier works have introduced momentum-dependent spectral weights in reciprocal space for phenomenological purposes. ARPES intensities corrected by matrix elements~\cite{ref17} and many-body spectral functions~\cite{ref18} both produce modifications of the density of states (DOS) that depend on the wavevector \(k\). DOS modifications inspired by Tsallis statistics~\cite{ref13} introduce \emph{q}-deformed Fermi distributions. Lifshitz transitions~\cite{ref19,ref20} generate changes in the nature of Van Hove singularities (VHS) driven by topology. A complementary, Hamiltonian-based approach is the engineering of higher-order Van Hove singularities (HOVHS). There, the gradient and the determinant of the Hessian matrix of the dispersion relation vanish simultaneously. This yields a power-law divergence, \(\rho(E) \propto \left| E\  - \ E_{VH} \right|^{- 1/4}\), classified as type \(A_{3}\)~\cite{ref20,ref21}. Chandrasekaran et al.~\cite{ref21} showed, using a model of the Sr\(_{2}\)RuO\(_{4}\) surface constrained by angle-resolved photoemission and quasiparticle-interference data, that an octahedral rotation of \(\theta\  \approx \ 9{^\circ}\ \) turns a VHS into a HOVHS. The framework presented here offers a distinct but complementary route. The same power-law exponent, \(1/4\), is obtained through \(J_{d}\) with \(|d| = 2\ (\nu = 1/2)\) while keeping the Hamiltonian fixed. The key difference is that the \(J_{d}\)-renormalised VHS remains finite rather than diverging (Section~II.B.5). Self-energy approaches in the context of dynamical mean-field theory~\cite{ref22} redistribute spectral weight without shifting the poles. None of these approaches changes the analytic character of a van Hove singularity through the integration measure alone, at fixed Hamiltonian.

\subsubsection{Candidate measures}
Consider candidate measures \(W(x)\), with \(x = |\mathbf{k}|/k_{c}\) (Fig.~\ref{fig:3}(a)), and three criteria: (i) exact compact support, \(W(x) = 0\) for \(x \geq 1\); (ii) a change of the analytic class of a boundary-pinned van Hove singularity (\(x_{VH} = 1\)); (iii) continuous tunability of that change by a single parameter.

The Gaussian, \(W(x) = \exp( - x^{2}/\sigma^{2})\), is smooth and widely used as a momentum-space regulator, but \(W(1) = \exp( - 1/\sigma^{2}) > 0\) for any finite σ: it has no compact support. At a boundary-pinned saddle point the co-area formula gives \(g_{W}(E) \simeq W(1)A\ln|\Lambda/(E - E_{VH})|\): the logarithmic divergence is rescaled but never removed.

The Lorentzian, \(W(x) = (1 + x^{2}/\kappa^{2})^{- 1}\), shares the same deficiency: \(W(1) > 0\), no compact support, and an unchanged singularity class. It is appropriate as a quasiparticle-broadening model but not as a reciprocal-space confinement measure.

The abrupt cutoff, \(W(x) = \Theta(1 - x)\), has exact compact support but is discontinuous at \(x = 1\) and has no free parameter. At a boundary-pinned saddle point it merely removes the states on one side of the boundary, so the van Hove singularity remains logarithmic with a reduced prefactor.

Definition\textbf{.} The Euler Beta function is defined by

\begin{equation}
B(a,b) = \int_{0}^{1}{t^{a - 1}(1 - t)^{b - 1}dt} = \frac{\Gamma(a)\Gamma(b)}{\Gamma(a + b)}\ ,\ \ \ \ \ \ \ \ a,b > 0.
\label{eq:15}
\end{equation}

where Γ is the Euler Gamma function. \(B(a,b) = B(b,a)\), and the right-hand side continues \(B(a,b)\) analytically to negative non-integer arguments; it has poles when either argument is zero or a negative integer. This continuation is used in Sec.~V.E.

The power-law monomial, \(W(x) = (1 - x)^{\alpha}\), is compact, continuous and has one free parameter. Near the boundary it vanishes as \(s^{\alpha}\), where \(s = 1 - x\) is the distance to the boundary, exactly as \(J_{d}\) does with \(\alpha = \nu\), since \((1 - x^{2})^{\nu} = 2^{\nu}(1 - x)^{\nu}\lbrack 1 + O(1 - x)\rbrack\). The local analysis of Sec.~V.C depends only on this exponent. The monomial therefore produces the same cusp exponent \(\alpha/2\), the same Beta-function amplitude up to a factor \(2^{\nu}\), and the same change of regime at \(\alpha = 2\) as \(J_{d}\) with \(\nu = \alpha\). Exact lattice integration confirms that \(J_{d}\) and \((1 - x)^{\nu}\) give the same exponent (Fig.~\ref{fig:3}(b)).

\subsubsection{What is essential: the power-law zero at the boundary}
The d-deformed family satisfies all three criteria, and so does any measure that vanishes as a power of the distance to the compact-support boundary. The relevant properties are therefore properties of the class \(W \propto s^{\nu}\), of which \(J_{d}\) is a natural representative:

Property 1 --- Exact compact support with smooth vanishing. \(J_{d}(1) = 0\) exactly for all \(\nu > 0\), and \(J_{d}(x)\sim\ 2^{\nu} \cdot (1 - x)^{\nu} \rightarrow 0\) continuously as \(x \rightarrow 1^{-}\). After calibration, the support boundary passes through the zone-boundary points of interest; for an isotropic support it coincides with the BZ boundary only at those points (Section~II, Eq.~\eqref{eq:14}). Gaussian and Lorentzian distributions do not satisfy this property. The hard cutoff satisfies it, but discontinuously. The monomial form also satisfies it.

Property 2 --- Power-law cusp at a boundary-pinned VHS with a tunable exponent. As derived in Sec.~V.C [Eq.~\eqref{eq:34}], for \(0 < \nu < 2\) the cusp exponent is \(\nu/2 = 1/(2|d|)\), tunable continuously between 0 (logarithmic limit) and 1. The same exponent and amplitude are obtained for any measure with the same boundary exponent.

Property 3 --- Change of regime at \(\nu = 2\). For \(\nu < 2\) the cusp \(|E - E_{VH}|^{\nu/2}\) is the leading correction to \(g_{d}(E_{VH})\). For \(\nu > 2\) the integral

\begin{equation}
I(\lambda) = \int_{0}^{\Lambda}{\frac{y^{\nu}}{\sqrt{y^{2} + \lambda}}dy}
\label{eq:16}
\end{equation}

acquires an analytic linear term, \(I(\lambda) = I(0) + I'(0)\lambda + \ldots\) with \(I'(0) = - \lbrack 2(\nu - 2)\rbrack^{- 1}\) for \(\Lambda = 1\), which dominates as \(\lambda \rightarrow 0\). The non-analytic term \(\propto \lambda^{\nu/2}\) does not disappear: it becomes subleading, and it is replaced by \(\lambda^{n}\ln\lambda\) when \(\nu = 2n\) is an even integer. For \(\nu > 2\) the van Hove feature is therefore weakened to a singularity in a higher derivative of \(g_{d}\), as confirmed numerically in Fig.~\ref{fig:3}(c). This change of regime is again a property of the boundary exponent and not of the specific d-deformed form.

What distinguishes \(J_{d}\) within this class is therefore not its boundary behaviour but its origin: the exponent \(\nu = 1/|d|\) and the cutoff \(k_{c}\) are tied, through Eqs.~\eqref{eq:9} and \eqref{eq:14}, to a single deformed uncertainty relation, which gives the two parameters a common interpretation and a calibration rule. The relation between ν and d depends, however, on how the one-dimensional measure is extended to D dimensions (Sec.~III); the line shapes themselves depend only on ν.

\subsubsection{Comparison with related spectral-weight modifications in the literature}
Lifshitz transitions~\cite{ref19} alter the topology of the Fermi surface and can convert a van Hove singularity (VHS) from one type to another. However, this occurs through a change in the Hamiltonian (pressure, doping, strain), not through a deformation of the spectral measure. The framework presented here produces a qualitatively similar transition in the character of the VHS, from logarithmic to power-law and finally to analytic, while keeping the Hamiltonian strictly fixed. These two mechanisms are physically complementary and, in principle, experimentally separable. A Lifshitz transition shifts the energy of the VHS, whereas the measure-induced transition does not.

Self-energy modifications, within dynamical mean-field theory~\cite{ref22} and studies of the Hubbard model at the van Hove filling~\cite{ref23}, can redistribute spectral weight and generate "non-Fermi-liquid" exponents in the vicinity of a VHS. Such approaches modify the spectral function \(A(k,\ \omega)\) --- and consequently the density of states (DOS) --- through quasiparticle broadening and lifetime effects. They derive from the Hamiltonian and are energy-dependent. By contrast, the measure \(J_{d}(k)\) proposed here is purely kinematic and energy-independent. It reweights the integration measure in \(k\)-space without altering the pole structure. In a combined treatment (Eq.~\eqref{eq:48}, Sec.~IX), \(J_{d}\) would multiply the full spectral function \(A_{n}(k,\ E)\). The two effects would then be, in principle, separable owing to their different dependences on \(k\).

Modifications inspired by Tsallis statistics~\cite{ref13} introduce a q-deformed Fermi distribution, which alters the thermal occupation but not the density of states itself. The d-deformed exponential used in this work belongs to the same mathematical family [Eq.~\eqref{eq:4}], but it is applied to the phase-space measure rather than to the distribution function. The resulting effect is present already at zero temperature, and the two approaches are complementary at finite temperature.

\subsubsection{Summary}
Among simple one-parameter measures that are non-negative, normalisable and calibratable to the Brillouin zone, those that vanish as a power \(s^{\nu}\) of the distance to the compact-support boundary, with \(J_{d}\) as the representative generated by the d-deformed uncertainty relation, provide simultaneously (1) exact compact support with a continuous power-law zero at the boundary, (2) a continuously tunable cusp exponent \(\nu/2\) at boundary-pinned van Hove singularities, and (3) a change of regime at \(\nu = 2\), above which the cusp is subleading to an analytic term. Gaussian, Lorentzian and hard-cutoff weights do not have these properties.

The sequence presented in Sec.~V.D (logarithmic divergence, finite power-law cusp, and analytic leading behaviour with a subleading cusp) is therefore a generic consequence of a power-law zero of the measure at a symmetry-pinned saddle point, controlled by a single exponent at fixed Hamiltonian.

\subsubsection{Comparison with higher-order Van Hove singularities: complementary but distinct mechanisms}
The engineering of higher-order Van Hove singularities (HOVHS) by Chandrasekaran et al.~\cite{ref21} in Sr\(_{2}\)RuO\(_{4}\) provides an ideal case study to position the \emph{d}-deformed framework within the current state of the art. Both approaches produce power-law exponents near a VHS, but through mechanisms that are physically distinct and, in principle, experimentally separable.

\begin{figure}[tb]
\centering
\includegraphics[width=\linewidth]{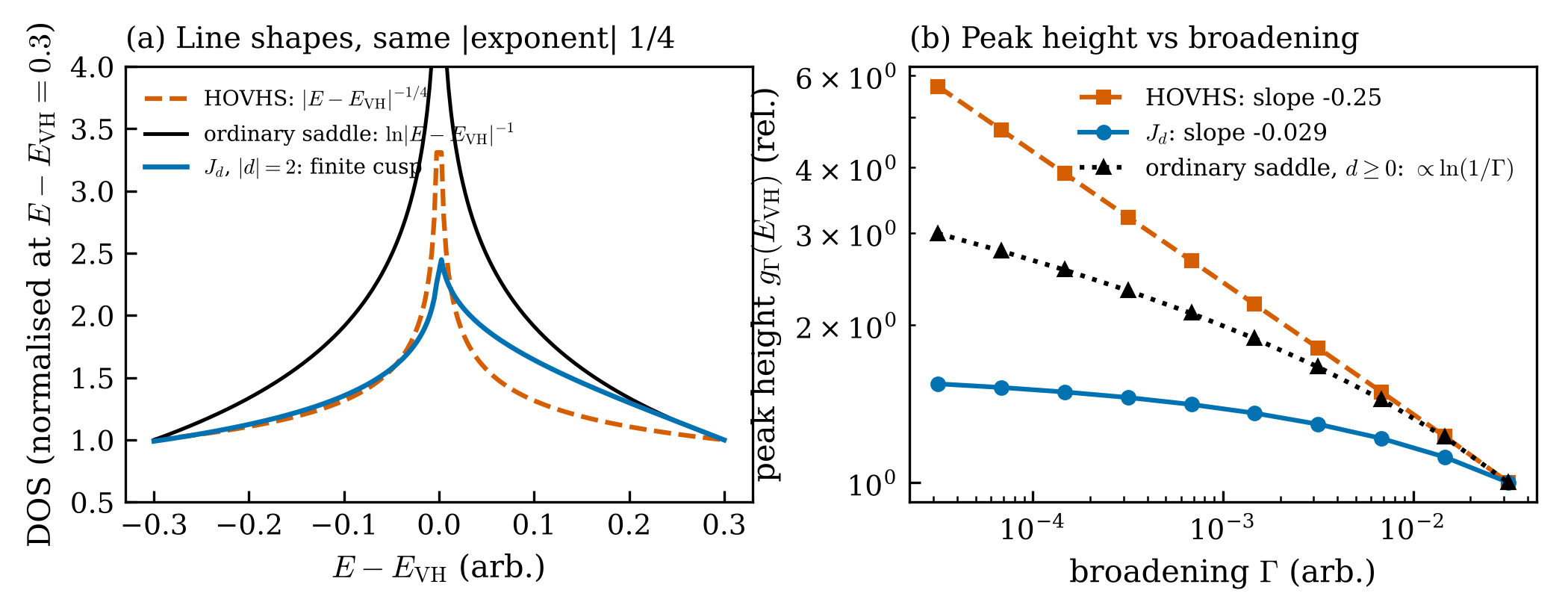}
\caption{Higher-order van Hove singularity versus measure-induced cusp (local models, arbitrary units). (a) Line shapes near \(E_{VH}\): ordinary saddle point (logarithmic), \(A_{3}\)-type higher-order singularity (\(|E - E_{VH}|^{- 1/4}\)) and boundary-pinned saddle point with \(J_{d}\), \(|d| = 2\) (finite cusp of exponent 1/4). (b) Peak height after Lorentzian broadening of width Γ: it grows as \(\Gamma^{- 1/4}\) for the higher-order singularity, logarithmically for an ordinary saddle point (any measure with \(J(\mathbf{k}_{VH}) > 0\), including \(d \geq 0\); Sec.~II.C), and saturates for the \(J_{d}\) cusp.}
\label{fig:4}
\end{figure}

\paragraph*{a.~A shared exponent magnitude.}
Chandrasekaran et al.~\cite{ref21} found that near the M point of the reconstructed Sr\(_{2}\)RuO\(_{4}\) surface the \(d_{xy}\) van Hove band acquires a power-law divergence, \(\rho(E) \propto |E - E_{VH}|^{- 1/4}\), at a critical octahedral rotation angle \(\theta_{c} \approx 9{^\circ}\), close to the rotation of about 8° inferred for the actual surface, where the quadratic terms of the dispersion along \(\bar{\Gamma}\)--\(\bar{M}\) vanish. In the present framework an exponent of the same magnitude, \(\nu/2 = 1/4\), is obtained with \(|d| = 2\) (\(\nu = 1/2\)), but with the opposite sign: it describes a finite cusp, \(g_{d}(E_{VH}) - g_{d}(E) \propto |E - E_{VH}|^{1/4}\), rather than a divergence (Fig.~\ref{fig:4}(a)). The exponent follows from Eq.~\eqref{eq:34} and is confirmed by exact lattice integration (Sec.~V.C).

\paragraph*{b.~The decisive distinction: divergent vs finite DOS at \texorpdfstring{$E_{VH}$}{E\_VH}.}
The two mechanisms differ in the value of the DOS at \(E_{VH}\). For an \(A_{3}\)-type higher-order singularity, \(g(E_{VH})\) diverges and is limited only by the quasiparticle broadening Γ. For a boundary-pinned saddle point with measure \(J_{d}\), \(g_{d}(E_{VH})\) is finite for every \(\nu > 0\), because \(J_{d}\) vanishes on the same level set on which \(|\nabla_{\mathbf{k}}E|\) vanishes.

This distinction can be measured directly by scanning tunnelling spectroscopy (STS) at millikelvin temperatures, where spectral broadening is small. Consider a Van Hove singularity (VHS) pinned at a contour (\(x_{VH} = 1\), as in the \(M\)-point reconstruction in Sr\(_{2}\)RuO\(_{4}\)). If the peak in \(g(V)\) continues to grow as the temperature decreases and the broadening \(\Gamma\) tends to zero, the density of states (DOS) is divergent (HOVHS). If the peak saturates at a finite value, independent of broadening, the DOS is finite and the \(J_{d}\)- mechanism may be at work. For a divergence the broadened peak height grows as a power of 1/Γ, whereas for the finite cusp it saturates (Fig.~\ref{fig:4}(b)).

\paragraph*{c.~One-parameter tuning: \texorpdfstring{$\theta$ vs $|d|$}{theta vs |d|}.}
A second distinction concerns the tuning parameter. In Ref.~\cite{ref21} the rotation angle \(\theta\) tunes the dispersion through a higher-order critical point: the singularity is logarithmic (\(A_{1}\)) away from \(\theta_{c}\) and of higher order (\(A_{3}\)) at \(\theta_{c}\). In the d-deformed framework \(|d|\) drives a monotonic crossover at fixed dispersion: as \(|d|\) decreases from ∞ to 1/2, the boundary-pinned singularity evolves from logarithmic to finite power-law cusps of increasing exponent \(\nu/2\), and for \(|d| < 1/2\) the cusp becomes subleading to an analytic term. No value of \(\theta\) produces a finite DOS at \(E_{VH}\) in the higher-order scenario.

\paragraph*{d.~Prediction: branch-amplitude ratio.}
A second, calibration-free signature is the relation between the two branches of the line shape. For a boundary-pinned saddle point both branches approach \(g_{d}(E_{VH})\) with the same exponent \(\nu/2\) but with different amplitudes (for odd integer ν the secondary amplitude vanishes), and their ratio is universal, \(\rho(\nu) = \cos(\pi\nu/2)\) [Eq.~\eqref{eq:39}]. For \(|d| = 2\) (\(\nu = 1/2\)) one finds \(\rho = 1/\sqrt{2} \approx 0.707\): both branches lie below \(g_{d}(E_{VH})\), which is a cusp maximum, and the secondary branch has 71\% of the amplitude of the principal one. The ratio vanishes at \(|d| = 1\) and changes sign for \(|d| < 1\), where \(g_{d}\) becomes monotonic across \(E_{VH}\). It is measured as the ratio of the intercepts (not of the slopes, which coincide) of the two branches in a log--log plot of \(|g(E) - g(E_{VH})|\) versus \(|E - E_{VH}|\), and is accessible with millikelvin STS setups such as that of Ref.~\cite{ref21}. Whether a measure of this type is realised in Sr\(_{2}\)RuO\(_{4}\) is an empirical question; the comparison shows only that the two mechanisms are experimentally distinguishable.

\subsection{The sector \texorpdfstring{$d\geq 0$}{d >= 0}: smooth measures and their known limits}
The construction of Sec.~III applies to every \(d\): the inverse weight \(J_{d} = \Omega_{d}^{-1} = (1 + d\beta p^{2})^{-1/d}\) [Eqs.~\eqref{eq:4} and \eqref{eq:17}] is defined for \(d \geq 0\) as well. In this sector it is smooth and strictly positive for all momenta and has no compact support (Table~\ref{tab:I}). Two results carry over unchanged. First, the co-area factorization \(g_{d}(E) = \langle J_{d}\rangle_{E}\, g_{0}(E)\), Eqs.~\eqref{eq:27}--\eqref{eq:28}, is an exact identity for any positive measure, hence for every \(d\). Second, because \(J_{d}(\mathbf{k}_{VH}) > 0\) at every saddle point, every van Hove singularity is in the interior regime of Sec.~V.A, \(g_{d}(E) \simeq J_{d}(\mathbf{k}_{VH})\, A\ln|\Lambda/(E - E_{VH})|\): its energy and its logarithmic class are those of \(g_{0}(E)\), and only its amplitude is rescaled. Likewise the Dirac DOS of graphene remains linear, with its slope reduced by \(J_{d}(\mathbf{k}_{K})\), and the strain-split intensity ratio of Eq.~\eqref{eq:41} keeps its form, since it requires only \(J_{d}(\mathbf{k}_{1}) \neq J_{d}(\mathbf{k}_{2})\).

Three members of this sector reproduce results that are already established. (i) For \(d = 1\), \(J = (1 + \beta p^{2})^{-1}\) is the invariant momentum measure of the Kempf--Mangano--Mann algebra~\cite{ref8}, and the corresponding modification of the density of states in momentum space has been analysed in the minimal-length literature~\cite{ref24}. (ii) For \(d \rightarrow 0\), \(J = \exp(-\beta p^{2})\) is a Gaussian momentum weight. It has the same form as the parallel-momentum filter of tunnelling discussed in Sec.~VIII, \(\exp(-z k_{\parallel}^{2}/\kappa)\), with \(\beta\hslash^{2} = z/\kappa\), so that in this limit the measure coincides with a known property of STS rather than with new physics. (iii) For \(0 < d < 1\), \(J\) decays as a power law, \(J \propto p^{-2/d}\) for \(\beta p^{2} \gg 1\), and interpolates between the Gaussian and the Lorentzian forms; for \(1 < d < 2\) the decay is slower still. In all these cases the framework reduces to a smooth, momentum-dependent spectral weight of the kind produced by photoemission matrix elements~\cite{ref17} or by many-body redistribution of spectral weight~\cite{ref18}.

This sector is therefore a consistency check of the framework rather than a source of new line shapes. It also shows a limitation: since every smooth positive weight rescales amplitudes in the same way, \(d \geq 0\) cannot be separated from matrix-element or tunnelling effects by line shapes alone, and can be constrained only through the momentum dependence of amplitude ratios (Sec.~VI). The sector \(d < 0\) differs in kind. Only there can \(J_{d}\) vanish on a level set that contains a saddle point, and only there does the analytic class of the singularity change (Secs.~V.B--V.E). The restriction to \(d < 0\) in the rest of the paper is therefore not an arbitrary choice: it is the only sector in which the measure produces a calibration-free signature.

The two sectors are separated experimentally by the broadening dependence of the van Hove peak [Fig.~\ref{fig:4}(b)]: for \(d \geq 0\), as for \(J \equiv 1\), the peak height grows logarithmically as \(\Gamma \rightarrow 0\); for a higher-order singularity it grows as a power of \(1/\Gamma\); and for \(d < 0\) with a boundary-pinned saddle point it saturates. The factorization and the rescaling of interior singularities hold exactly for every \(d\), whereas the identification of the limits \(d = 1\) and \(d \rightarrow 0\) with the Kempf--Mangano--Mann measure and with the tunnelling filter is a correspondence of functional form, not a derivation of one from the other.

\section{From \texorpdfstring{$d$}{d}-GUP to a reciprocal-space measure}
The fundamental step consists in reinterpreting the \emph{d}-deformed uncertainty structure as a generator of a measure in phase space. We introduce a positive deformation factor \(\Omega_{d}\left( \mathbf{k} \right)\) and its inverse measure weight

\begin{equation}
J_{d}\left( \mathbf{k} \right) = \Omega_{d}\left( \mathbf{k} \right)^{- 1}.
\label{eq:17}
\end{equation}

This choice mirrors the minimal-length construction of Kempf, Mangano and Mann~\cite{ref8}: a deformed commutator \(\lbrack x,p\rbrack = i\hslash\Omega(p)\) implies, in one dimension, the invariant momentum measure \(dp/\Omega(p)\), so that the factor multiplying the uncertainty bound acts as an inverse weight on momentum states. We adopt the same rule, \(J_{d} = \Omega_{d}^{- 1}\) with \(\Omega_{d} = \exp_{d}(\beta p^{2})\), as the definition of the effective measure. It is a phenomenological ansatz, not a consequence of the microscopic dynamics of Bloch electrons.

One further remark clarifies the status of this ansatz: in \(D > 1\) dimensions the measure is not fixed by the one-dimensional construction. For the algebra \(\lbrack x_{i},\ p_{j}\rbrack = iħ\lbrack f(p)\delta_{ij} + g(p)p_{i}\ p_{j}\rbrack\) the Liouville-invariant phase-space weight is \(1/\{ f^{D - 1}\lbrack f + g\ p²\rbrack\}\)~\cite{ref24}.

The isotropic choice \(f = \Omega_{d}\), \(g = 0\) therefore gives \(J = \Omega_{d}^{- D}\), i.e. \(\nu = D/|d|\), whereas \(J = \Omega_{d}^{- 1}\) corresponds to a particular choice of g (for example \(f = \Omega_{d}\) with \(f + gp² = 1\)). Every line-shape result of Secs.~V--VIII is expressed through ν and is unaffected by this choice; only the conversion between ν and d is convention-dependent. With the isotropic Liouville measure, the values of \(|d|\) quoted below for \(D = 2\) must be multiplied by 2.

For the isotropic compact-support case, a useful dimensionless coordinate is

\begin{equation}
x = \frac{\left| \mathbf{k} \right|}{k_{c}},
\label{eq:18}
\end{equation}

where \(k_{c}\) is calibrated against a relevant Brillouin-zone boundary. For \(d < 0\), one obtains the representative form

\begin{equation}
\Omega_{d}(x) = \left( 1 - x^{2} \right)^{- 1/|d|},\quad\quad J_{d}(x) = \left( 1 - x^{2} \right)^{1/|d|},\quad\quad 0 \leq x < 1.
\label{eq:19}
\end{equation}

\begin{figure}[tb]
\centering
\includegraphics[width=\linewidth]{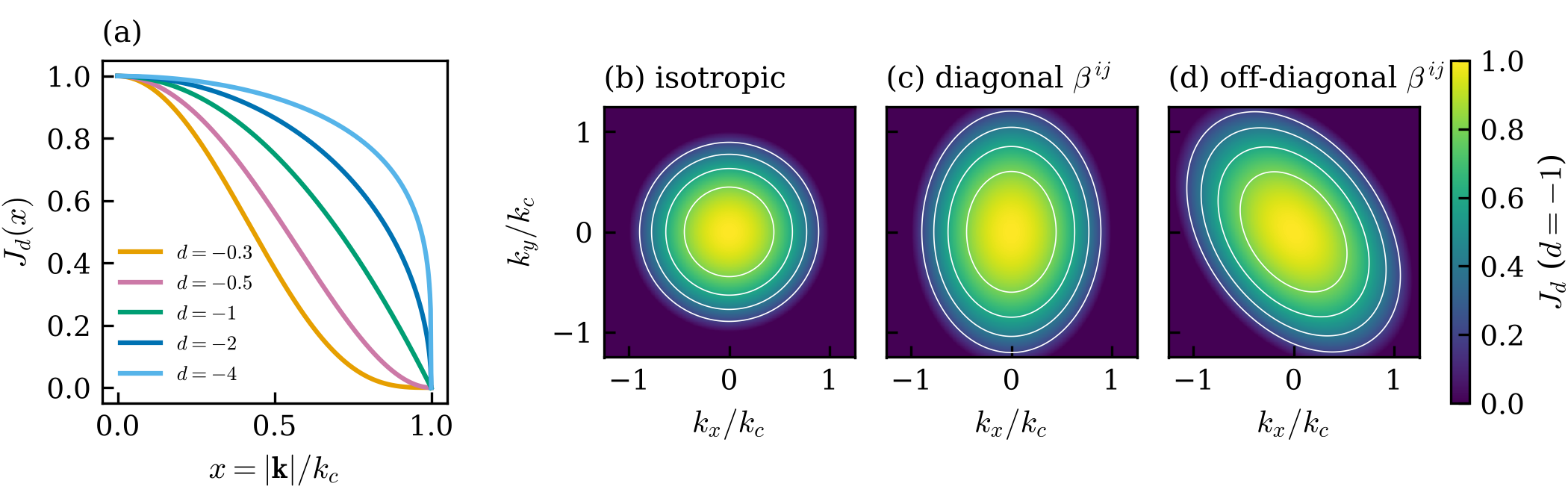}
\caption{Compact-support measure. (a) \(J_{d}(x) = (1 - x^{2})^{1/|d|}\) for \(d = - 0.3\), \(- 0.5\), \(- 1\), \(- 2\) and \(- 4\). (b)--(d) \(J_{d}(\mathbf{k})\) for \(d = - 1\): (b) isotropic, (c) diagonal tensor \(\beta^{ij}\) (elliptical support), (d) tensor with an off-diagonal component (rotated ellipse), Eq.~\eqref{eq:42}; white lines are contours at 0.2, 0.4, 0.6 and 0.8.}
\label{fig:5}
\end{figure}

The measure (Fig.~\ref{fig:5}) vanishes at the compact-support boundary and is regular inside the allowed region. Unlike a sharp cutoff, it provides a continuous attenuation of the spectral weight near the boundary. Unlike a Gaussian regulator, it has an exact finite support. The exponent \(1/|d|\) controls how rapidly the measure collapses at the boundary.

For anisotropic crystals, \(\beta\) must be promoted to a positive-definite tensor \(\beta_{ij}\), and the radial argument becomes a quadratic form,

\begin{equation}
\rho^{2}\left( \mathbf{k} \right) = \mathbf{k}^{T}\mathbf{Bk},
\label{eq:20}
\end{equation}

where \(\mathbf{B}\) is proportional to \(\hslash^{2}\beta^{ij}\) after the chosen calibration. The compact support is then defined by

\begin{equation}
\rho^{2}\left( \mathbf{k} \right) < \frac{1}{|d|}.
\label{eq:21}
\end{equation}

This makes the compact domain ellipsoidal in the simplest anisotropic approximation. More generally, the boundary can be chosen to coincide with the actual Brillouin-zone geometry, allowing a direction-dependent calibration,

\begin{equation}
k_{c} \rightarrow k_{c}\left( \widehat{\mathbf{k}} \right),
\label{eq:22}
\end{equation}

while keeping \(d\) global. This notation avoids the ambiguity of using \(d\) both as a scalar and as a function of direction. In the manuscript, \(d\) is treated as a global deformation index unless explicitly stated otherwise. The resulting framework separates three components: (i) \(E_{n}\left( \mathbf{k} \right)\), determined by the Hamiltonian; (ii) \(\mathbf{k} \sim \mathbf{k} + \mathbf{G}\), determined by lattice periodicity; (iii) \(J_{d}\left( \mathbf{k} \right)\), determined by the \emph{d}-deformed reciprocal-space measure.

This separation constitutes the main conceptual safeguard of the paper. It prevents the model from being misread as a modification of Bloch theory. Instead, it positions the model as a controlled deformation of state counting. Note that an isotropic measure in \(|\mathbf{k}|\) is not invariant under \(\mathbf{k} \rightarrow \mathbf{k} + \mathbf{G}\). It is defined on the first Brillouin zone, with the boundary of its support passing through the symmetry points of interest (Sec.~V.B). A lattice-periodic weight with the same power-law zero at those points has the same local behaviour there. We verified this explicitly for the square lattice with \(J = |\cos(k_{x}a/2)\cos(k_{y}a/2)|^{\nu}\), which vanishes as \(s^{\nu}\) on all zone edges and is invariant under \(\mathbf{k} \rightarrow \mathbf{k} + \mathbf{G}\): exact integration gives the same exponents and branch-amplitude ratios as the isotropic measure (Table~\ref{tab:III}). After this periodic extension, a saddle point on the zone boundary receives weight from both sides of the boundary: the neighborhood of X consists of two half-neighborhoods, at (π/a, 0) and (−π/a, 0), on each of which Eq.~\eqref{eq:31} applies. The one-sided amplitudes of Sec.~V.C must therefore be doubled at such points; the exponents and the ratio ρ are unchanged.

\begin{table}[tb]
\caption{Exact verification of the boundary-pinned line shape on the square lattice (\(k_{c} = \pi/a\), no broadening). Exponents from log--log fits over \(10^{-7} \leq |E - E_{VH}|/t \leq 10^{-5}\); the principal branch is \(E > E_{VH}\) because the radial curvature at X is negative. \(\rho\) is the ratio of secondary to principal amplitudes at \(|E - E_{VH}| = 10^{-7}t\). The rows with \(\nu > 2\) give the exponent of the non-analytic remainder after subtraction of the linear term (local model, Sec.~II.B). Rows marked periodic use the lattice-periodic weight \(J = |\cos(k_{x}a/2)\cos(k_{y}a/2)|^{\nu}\) (fits over \(10^{-7}\)--\(10^{-6}t\)); the small differences from the isotropic fits for \(\nu = 3/2\) reflect the different fit windows and the \(O(E - E_{VH})\) correction. For the hollow-site row (\(\nu = 2\), marginal case), the fit columns give the coefficient of \(E\ln|E|\); the prediction is \(\pm 1/(4\pi^{2}) = \pm 0.025330\).}
\label{tab:III}
\begin{ruledtabular}
\begin{tabular}{lcccccc}
\(d\) & \(\nu\) & \(\nu/2\) & Fit, principal & Fit, secondary & \(\rho\) (lattice) & \(\cos(\pi\nu/2)\) \\
\hline
\(-2\) & 0.5 & 0.250 & 0.2500 & 0.2500 & 0.7071 & 0.7071 \\
\(-1\) & 1 & 0.500 & 0.5000 & no \(|\delta E|^{1/2}\) term & 0.0000 & 0.0000 \\
\(-2/3\) & 1.5 & 0.750 & 0.7461 & 0.7444 & \(-0.7046\) & \(-0.7071\) \\
\(-1/3\) & 3 & 1.500 (subleading) & 1.4999 & --- & --- & --- \\
\(-0.3\) & 3.33 & 1.667 (subleading) & 1.6658 & --- & --- & --- \\
\(-2\) (periodic) & 0.5 & 0.250 & 0.2500 & 0.2500 & 0.7071 & 0.7071 \\
\(-1\) (periodic) & 1 & 0.500 & 0.5000 & no \(|\delta E|^{1/2}\) term & 0.0000 & 0.0000 \\
\(-2/3\) (periodic) & 1.5 & 0.750 & 0.7478 & 0.7469 & \(-0.7052\) & \(-0.7071\) \\
hollow site (periodic) & 2 & \(E\ln|E|\) (marginal) & 0.025331 & \(-0.025330\) & \(-1.0000\) & \(-1\) \\
\end{tabular}
\end{ruledtabular}
\end{table}

\begin{figure}[tb]
\centering
\includegraphics[width=\linewidth]{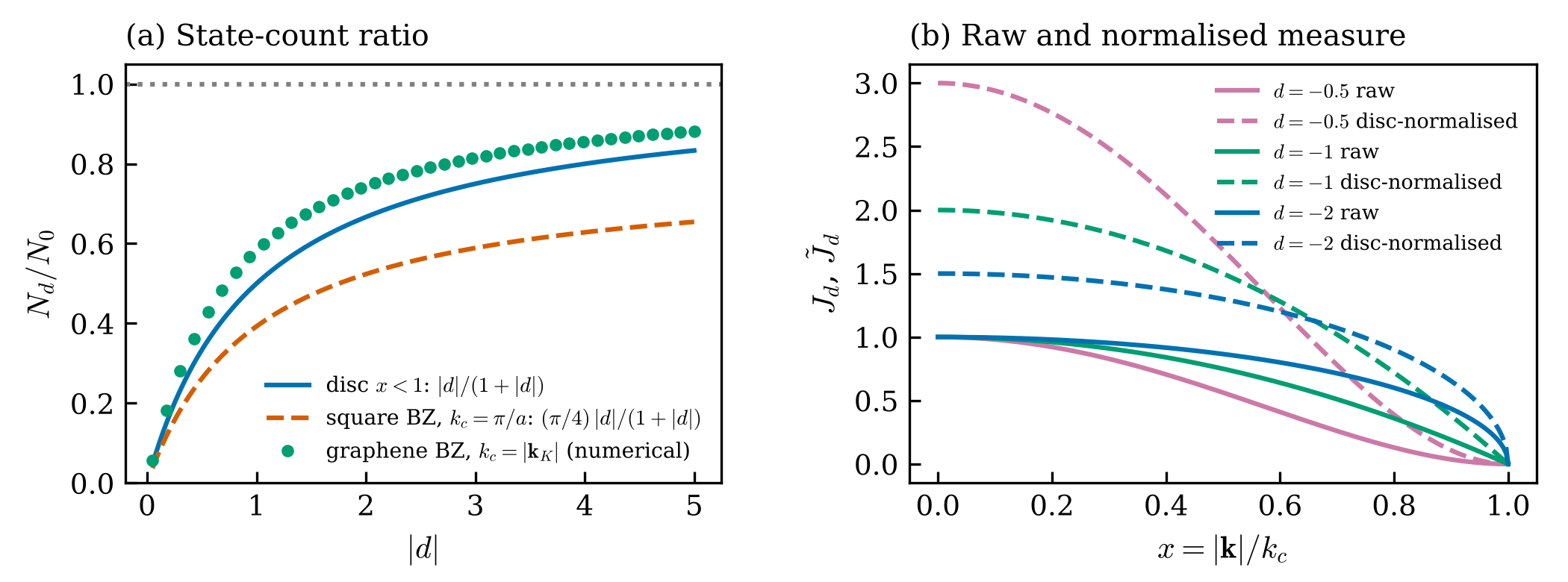}
\caption{State-counting sum rule. (a) \(N_{d}/N_{0}\) versus \(|d|\) for the disc \(x < 1\), for the square Brillouin zone with \(k_{c} = \pi/a\) (factor π/4 from the zone corners outside the support) and for the graphene zone with \(k_{c} = |\mathbf{k}_{K}|\) (numerical). (b) Raw measure \(J_{d}\) (solid) and disc-normalised \({\widetilde{J}}_{d} = J_{d}(1 + |d|)/|d|\) (dashed).}
\label{fig:6}
\end{figure}

A remark on normalization: the measure changes the total count of states, \(N_{d} = \int_{BZ}d^{2}k(2\pi)^{- 2}J_{d}(\mathbf{k}) \neq N_{0}\). For the isotropic 2D measure on the disc \(x < 1\), \(N_{d}/N_{0} = |d|/(1 + |d|) < 1\); relative to the actual Brillouin zone an additional geometric factor appears, e.g. π/4 for the square lattice with \(k_{c} = \pi/a\), whose zone corners lie outside the support (Fig.~\ref{fig:6} and Table~\ref{tab:IV}).

\begin{table}[tb]
\caption{Strategies for the state-counting sum rule when \(J_{d}\) is used as a spectral-weight factor. On the disc \(x < 1\), \(N_{d}/N_{0} = |d|/(1 + |d|)\); for the square lattice with \(k_{c} = \pi/a\) an additional factor \(\pi/4\) appears.}
\label{tab:IV}
\begin{ruledtabular}
\begin{tabular}{p{2.8cm}p{3.6cm}p{4.6cm}p{4.2cm}}
Strategy & Measure & Consequence & Use \\
\hline
A (this work) & \(J_{d}\), unnormalised & \(N_{d} < N_{0}\) & exponents, amplitude ratios, relative weights \\
B (normalised) & \(\widetilde{J}_{d} = J_{d}N_{0}/N_{d}\) & \(N_{d} = N_{0}\) & absolute DOS comparisons \\
Electron count & --- & chemical potential fixed by the physical density (Luttinger) & required before any comparison with data \\
\end{tabular}
\end{ruledtabular}
\end{table}

In the present framework \(J_{d}\) is used as a relative spectral-weight factor, not as a normalised probability measure. Observables such as exponents and intensity ratios of van Hove singularities do not depend on the global normalization. If \(N_{d} = N_{0}\) is required, \(J_{d}\) must be multiplied by \(N_{0}/N_{d}\), i.e. by \((1 + |d|)/|d|\) on the disc; this multiplies \(\langle J_{d}\rangle_{E}\) by the same constant and leaves the exponent \(\nu/2\) unchanged. Because removing states changes the electron count at fixed filling, the chemical potential must be fixed by the physical electron density (Luttinger theorem), not by \(N_{d}\), before any comparison with data.

\section{Density of states and co-area factorization}
The conventional density of states is

\begin{equation}
g_{0}(E) = \sum_{n}^{}{\int_{BZ}^{}\frac{d^{D}k}{(2\pi)^{D}}}\,\delta\left\lbrack E - E_{n}(\mathbf{k}) \right\rbrack.
\label{eq:23}
\end{equation}

The d-deformed density of states is defined by

\begin{equation}
g_{d}(E) = \sum_{n}^{}{\int_{BZ}^{}\frac{d^{D}k}{(2\pi)^{D}}}\, J_{d}(\mathbf{k})\,\delta\left\lbrack E - E_{n}(\mathbf{k}) \right\rbrack.
\label{eq:24}
\end{equation}

Using the co-area formula away from critical points of \(E_{n}(\mathbf{k})\), the integral can be written as

\begin{equation}
g_{d}(E) = \sum_{n}^{}{\int_{\Sigma_{n,E}}^{}\frac{dS}{(2\pi)^{D}}}\,\frac{J_{d}(\mathbf{k})}{\left| \nabla_{\mathbf{k}}E_{n}(\mathbf{k}) \right|},
\label{eq:25}
\end{equation}

where \(\Sigma_{n,E}\) is the constant-energy surface. Similarly,

\begin{equation}
g_{0}(E) = \sum_{n}^{}{\int_{\Sigma_{n,E}}^{}\frac{dS}{(2\pi)^{D}}}\,\frac{1}{\left| \nabla_{\mathbf{k}}E_{n}(\mathbf{k}) \right|}.
\label{eq:26}
\end{equation}

Therefore,

\begin{equation}
g_{d}(E) = \langle J_{d}\rangle_{E}\, g_{0}(E),
\label{eq:27}
\end{equation}

With

\begin{equation}
\langle J_{d}\rangle_{E} = \frac{\sum_{n}^{}{\int_{\Sigma_{n,E}}^{}d}S\mspace{6mu} J_{d}(\mathbf{k})/\left| \nabla_{\mathbf{k}}E_{n}(\mathbf{k}) \right|}{\sum_{n}^{}{\int_{\Sigma_{n,E}}^{}d}S/\left| \nabla_{\mathbf{k}}E_{n}(\mathbf{k}) \right|}.
\label{eq:28}
\end{equation}

These equations are exact identities: they follow directly from the co-area formula applied to the same integrand structure on both sides of Eq.~\eqref{eq:25}; they hold for \emph{any} positive measure \(J_{d}(\mathbf{k})\) --- continuous or not, vanishing on part of the Brillouin zone or not. No assumption about the smoothness of \(J_{d}\) has entered the derivation up to this point, and none of these equations is modified by the analysis of Sec.~V below.

What does depend on the analytic properties of \(J_{d}(\mathbf{k})\) is the behaviour of \(\langle J_{d}\rangle_{E}\) as \(E\) approaches the energy of a van Hove point \(\mathbf{k}_{VH}\), where \(\left| \nabla_{\mathbf{k}}E_{n}(\mathbf{k}) \right| \rightarrow 0\) on the constant-energy surface \(\Sigma_{n,E}\) and the denominator of Eq.~\eqref{eq:28} diverges. Two regimes must therefore be distinguished.

If \(\mathbf{k}_{VH}\) lies strictly inside the compact-support domain, \(J_{d}\) is smooth and non-vanishing throughout a neighbourhood of \(\mathbf{k}_{VH}\), and it can be pulled out of both integrals in Eq.~\eqref{eq:28} as the constant value \(J_{d}(\mathbf{k}_{VH})\): the leading singularity of \(g_{0}(E)\) is then simply rescaled by this constant. This is the case treated in Sec.~V. A below, and it is the only case in which the diverging numerator and denominator of Eq.~\eqref{eq:28} share a common, point-evaluated prefactor.

Suppose, on the other hand, that the saddle point lies exactly on the compact-support boundary. As shown in Section~V.B, this situation is generic for saddle points located at high-symmetry points on the Brillouin-zone boundary, such as \(X\) or \(M\). Then \(J_{d}(\mathbf{k})\) vanishes on precisely the same level set on which \(\left| \nabla_{\mathbf{k}}E_{n}(\mathbf{k}) \right| \rightarrow 0\).

The numerator and denominator of Eq.~\eqref{eq:28} then exhibit, respectively, divergent and vanishing behavior in the same shrinking neighborhood, and their ratio cannot be computed by replacing \(J_{d}(\mathbf{k})\) with a single pointwise value. This case requires the matched asymptotic expansion of Sec.~V.C. The singularity is neither simply rescaled nor uniformly suppressed: the two competing behaviors combine into a calculable line shape with a finite value \(g_{d}(E_{VH})\), approached through a power-law cusp of exponent \(\nu/2\). For \(|d| > 1/2\) (\(\nu < 2\)) this cusp is the leading correction; for \(|d| < 1/2\) (\(\nu > 2\)) it is subleading to an analytic linear term.

The statement that remains valid in both regimes, and which constitutes the main qualitative result of the paper, is that the position of a spectral feature is determined exclusively by \(E_{n}(\mathbf{k})\). The measure \(J_{d}(\mathbf{k})\) acts exclusively on the weight with which that feature contributes to the state count. Section~V demonstrates that this weighting can range from a simple rescaling of the amplitude to a complete alteration of the analytic nature of the singularity --- but it never shifts the energy associated with the spectral feature.

\section{Van Hove singularities as probes of reciprocal-space measure}
\subsection{Interior saddle points}
For a two-dimensional saddle point \(\mathbf{k}_{VH}\) strictly inside the compact-support domain (\(x_{VH} < 1\)), the dispersion may be expanded as

\begin{equation}
E\left( \mathbf{k} \right) \simeq E_{VH} + \frac{\alpha}{2}q_{x}^{2} - \frac{\gamma}{2}q_{y}^{2},\quad\quad\mathbf{q} = \mathbf{k} - \mathbf{k}_{VH}.
\label{eq:29}
\end{equation}

Since \(J_{d}\left( \mathbf{k} \right)\) is smooth and non-vanishing in a neighbourhood of \(\mathbf{k}_{VH}\) in this regime, the derivation of Sec.~IV applies without modification and

\begin{equation}
g_{d}(E) \sim J_{d}\left( \mathbf{k}_{VH} \right)\, A\ln\left| \frac{\Lambda}{E - E_{VH}} \right|,\quad\quad R_{VH}(d) = J_{d}\left( x_{VH} \right) = \left( 1 - x_{VH}^{2} \right)^{1/|d|}.
\label{eq:30}
\end{equation}

\begin{figure}[tb]
\centering
\includegraphics[width=\linewidth]{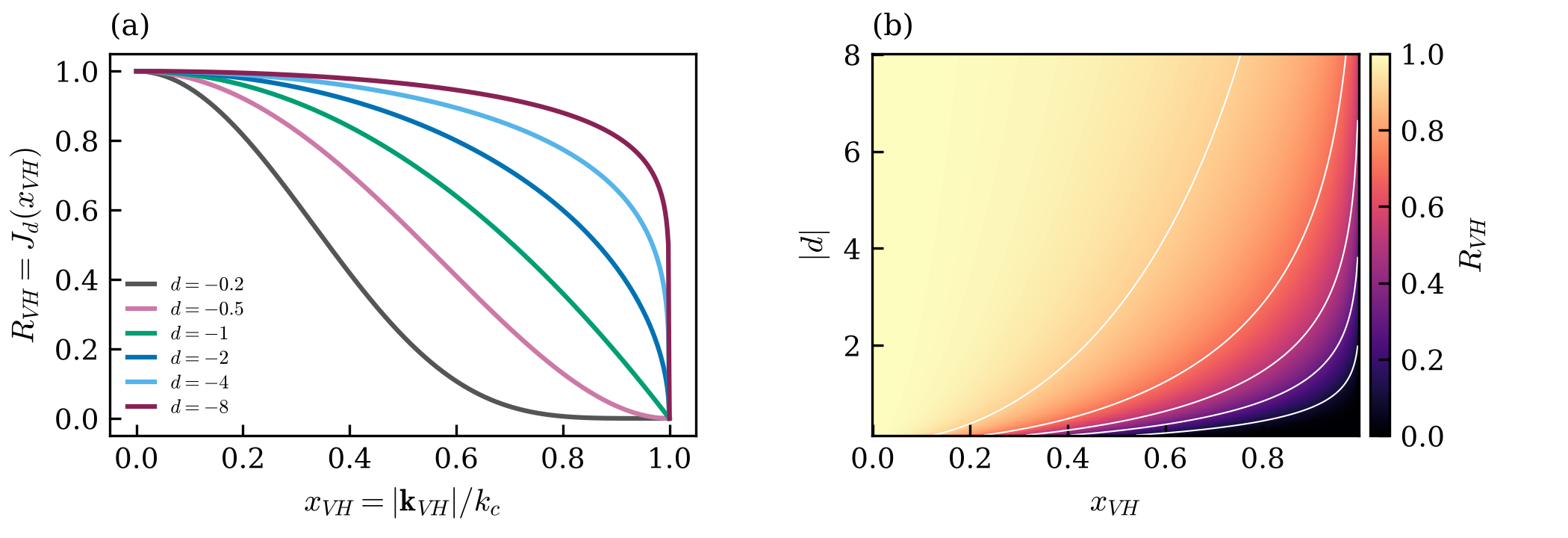}
\caption{Amplitude rescaling at interior saddle points, Eq.~\eqref{eq:30}. (a) \(R_{VH} = J_{d}(x_{VH})\) versus \(x_{VH}\) for \(d\) between \(- 0.2\) and \(- 8\). The formula applies to interior saddle points (\(x_{VH} < 1\), Sec.~V.A); at the boundary the line shape changes (Sec.~V.C). (b) \(R_{VH}\) as a function of \(x_{VH}\) and \(|d|\); white lines are contours at 0.1, 0.3, 0.5, 0.7 and 0.9.}
\label{fig:7}
\end{figure}

This result holds to leading order (Fig.~\ref{fig:7}) whenever \(x_{VH}\) is bounded away from 1. Caution: for boundary-pinned saddle points with \(x_{VH} = 1\) (the generic case at high-symmetry zone-boundary points X and M, as shown in Sec.~V.B), the formula \(R_{VH} = J_{d}(x_{VH})\) does not apply; see Sec.~V.C for the line shape.

\subsection{Saddle points pinned to the compact-support boundary: a symmetry-protected alignment}
In the square-lattice benchmark of Sec.~VII the relevant saddle point lies exactly on the compact-support boundary, at the X point \((\pi/a,0)\); in graphene the same happens for the M point if \(k_{c} = |\mathbf{k}_{M}|\). This is not accidental. Both points lie on a mirror line through Γ. The Hessian of \(E(\mathbf{k})\) at a reflection-invariant point is diagonal in coordinates that are even and odd under the reflection. The outward normal of the isotropic boundary \(x = |\mathbf{k}|/k_{c} = 1\) points along the same radial direction, which is even under the reflection, so it coincides with a principal axis of the saddle point. Choosing local coordinates with \(q_{x}\) along this axis, the distance to the boundary is, to leading order,

\begin{equation}
s\left( \mathbf{q} \right) \simeq - q_{x},\quad\quad J_{d}\left( \mathbf{q} \right) \simeq \Theta\left( - q_{x} \right)\left( \frac{2\left( - q_{x} \right)}{k_{c}} \right)^{\nu},\quad\quad\nu \equiv \frac{1}{|d|}.
\label{eq:31}
\end{equation}

Since this is a statement about the local tangent plane at a symmetry-fixed point, it holds regardless of whether the global compact-support boundary is modelled by the isotropic ansatz of Eq.~\eqref{eq:19} or by the exact Wigner--Seitz boundary of the actual Brillouin zone (hexagonal or square). The two coincide, as do their normals, at the \(X\) and \(M\) points. Away from these high-symmetry points, such alignment is not guaranteed, and the analysis that follows does not apply without modification. The sign of the radial curvature matters. In Eq.~\eqref{eq:29}, \(q_{x}\) is the radial direction, with curvature α. If the radial curvature is negative, as at the X point of the square lattice, where \(E \simeq E_{VH} - ta^{2}q_{x}^{2} + ta^{2}q_{y}^{2}\), the roles of the two branches below are interchanged (\(E - E_{VH} \rightarrow E_{VH} - E\)). We call principal the branch on which the energy shells cross the support boundary (the branch \(E < E_{VH}\) for \(\alpha > 0\)), and secondary the other one.

\subsection{Boundary-pinned saddle point: principal branch}
Substituting the boundary form of \(J_{d}\) into the defining double integral (Eq.~\eqref{eq:24}) and performing the \(q_{y}\) integration via the delta function gives, for \(E < E_{VH}\) (writing \(\lambda = 2\left( E_{VH} - E \right)/\alpha \geq 0\)),

\begin{equation}
g_{d}(E) = \frac{1}{2\pi^{2}\sqrt{\alpha\gamma}}\left( \frac{2}{k_{c}} \right)^{\nu}I(\lambda),\quad\quad I(\lambda) = \int_{0}^{\Lambda}\frac{y^{\nu}}{\sqrt{y^{2} + \lambda}}\, dy.
\label{eq:32}
\end{equation}

\begin{figure}[tb]
\centering
\includegraphics[width=0.80\linewidth]{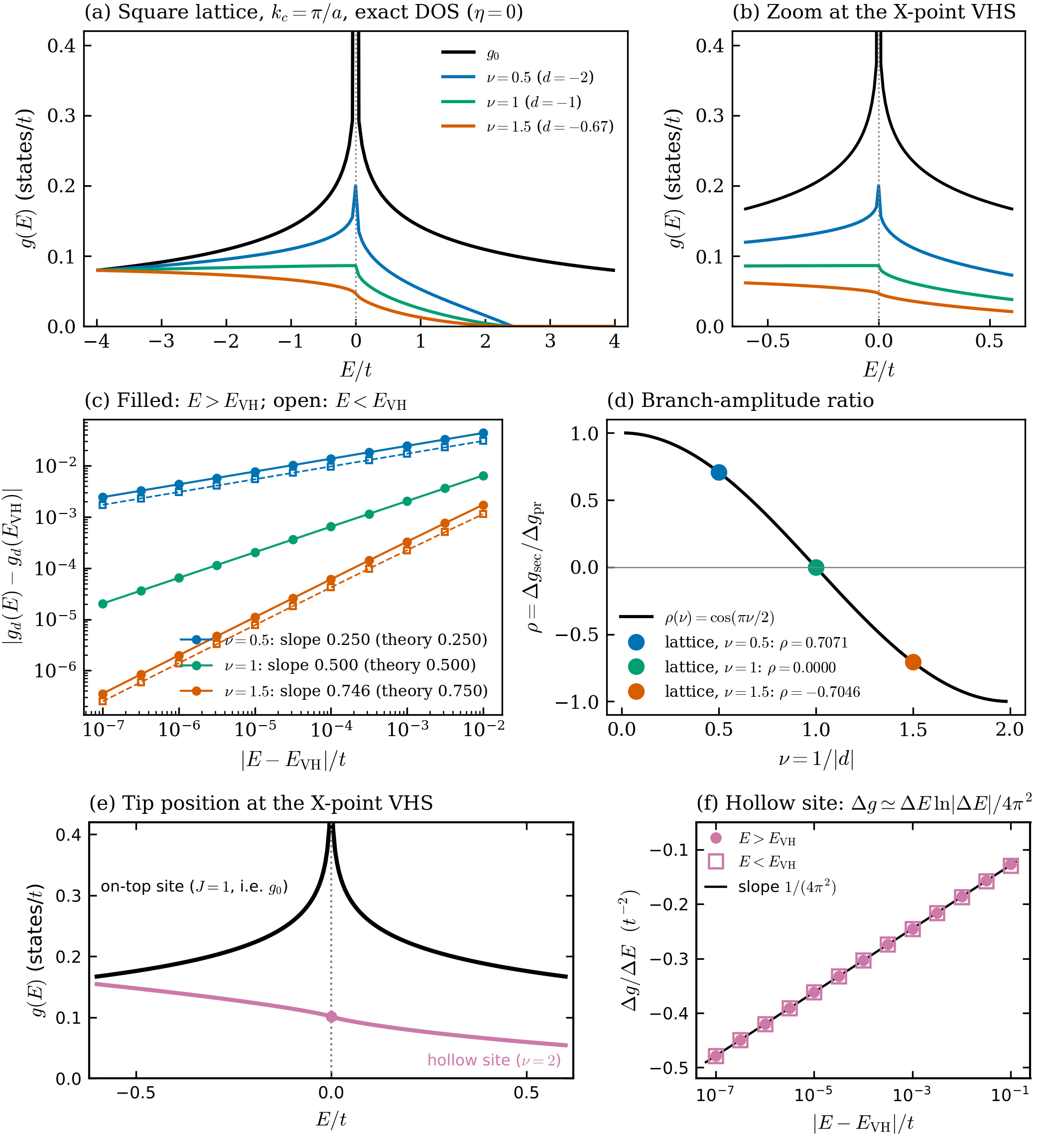}
\caption{Square lattice with \(k_{c} = \pi/a\), exact DOS without broadening. (a) \(g_{0}(E)\) and \(g_{d}(E)\) for \(\nu = 1/2\), 1 and 3/2 (\(d = - 2\), \(- 1\), \(- 2/3\)); states near the zone corners (band edges) lie outside the support. (b) Zoom near the X-point VHS at \(E = 0\): the divergence is replaced by a finite value. (c) \(|g_{d}(E) - g_{d}(E_{VH})|\) versus \(|E - E_{VH}|\) on the principal branch \(E > E_{VH}\) (filled symbols, fitted slopes in the legend) and on the secondary branch \(E < E_{VH}\) (open symbols); both follow \(|E - E_{VH}|^{\nu/2}\), and for \(\nu = 1\) the secondary branch has no \(|E - E_{VH}|^{1/2}\) term. (d) Branch-amplitude ratio from the lattice data (symbols) and \(\rho = \cos(\pi\nu/2)\) (line). (e) Local DOS at two STS tip positions for the same band: on-top site (\(J = 1\), identical to \(g_{0}\)), where the X-point singularity is logarithmic, and hollow site, \(J = 4\cos^{2}\left( k_{x}a/2 \right)\cos^{2}(k_{y}a/2)\), which vanishes as \(s^{2}\) at the zone edges (\(\nu = 2\)) and gives a finite \(g(E_{VH}) = 1/(\pi^{2}\ t)\) (dot). (f) Hollow site: \(\lbrack g(E) - g(E_{VH})\rbrack/(E - E_{VH})\) versus \(|E - E_{VH}|\) for both branches; the two branches coincide (\(\rho = - 1\)) and follow \(\ln|E - E_{VH}|/(4\pi^{2}t^{2})\) (line: analytic slope, fitted offset). Exact integration, no broadening.}
\label{fig:8}
\end{figure}

Differentiating under the integral sign and extending the (now convergent, for \(\nu < 2\)) result to \(\Lambda \rightarrow \infty\),

\begin{equation}
\frac{dI}{d\lambda} = - \frac{1}{4}\, B\left( \frac{\nu + 1}{2},\frac{2 - \nu}{2} \right)\lambda^{(\nu - 2)/2},
\label{eq:33}
\end{equation}

which integrates to the closed form

\begin{equation}
g_{d}(E) = g_{d}(E_{VH}) - K_{d}(E_{VH} - E)^{\nu/2} + O((E_{VH} - E)^{(\nu + 1)/2},E_{VH} - E),
\label{eq:34}
\end{equation}

\begin{equation}
K_{d} = \frac{1}{2\pi^{2}\sqrt{\alpha\gamma}}\left( \frac{2}{k_{c}} \right)^{\nu}\left( \frac{2}{\alpha} \right)^{\nu/2}\frac{B\left( \frac{\nu + 1}{2},\frac{2 - \nu}{2} \right)}{2\nu}.
\label{eq:35}
\end{equation}

\(g_{d}(E_{VH})\) is finite: the naive expectation of complete suppression, \(R_{VH} = J_{d}(x_{VH}) \rightarrow 0\), does not apply to a saddle point pinned to the boundary. The logarithmic divergence is regularised to a finite value, approached through a power-law singularity with exponent \(\nu/2 = 1/(2|d|)\). We verified this result by exact integration of the full square-lattice DOS, without broadening and without the local quadratic approximation (Fig.~\ref{fig:8} and Table~\ref{tab:III}). The fitted exponents agree with \(\nu/2\) to within 0.006 for \(\nu = 1/2\), 1 and 3/2; the residual deviations come from the correction terms in Eq.~\eqref{eq:34}. Corrections of relative order \(|E - E_{VH}|^{1/2}\) arise from the curvature of the support boundary and from the factor \((1 + x)^{\nu}\), both neglected in the local form (31), and an analytic \(O(E - E_{VH})\) term arises from the cutoff Λ. For negative radial curvature α is replaced by \(|\alpha|\) in Eqs.~\eqref{eq:32}--\eqref{eq:37}, and \(K_{d}\) is the contribution of one half-neighborhood (Sec.~III). Because the radial curvature at X is negative, the principal branch of Eq.~\eqref{eq:34} appears at \(E > E_{VH}\) on the square lattice (Sec.~V.B).

Exact pinning, \(x_{VH} = 1\), follows from calibrating \(k_{c}\) to the saddle point. If the saddle point lies slightly inside the support, \(x_{VH} = 1 - \delta\) (for example under strain or for a different calibration), the measure near the saddle point is \(J_{d} \approx \lbrack 2(\delta k_{c} - q_{x})/k_{c}\rbrack^{\nu}\). The logarithmic divergence then returns, with amplitude \(J_{d}(x_{VH}) \approx (2\delta)^{\nu}\), for \(|E - E_{VH}| \lesssim |\alpha|(\delta k_{c})^{2}/2\), while the cusp of Eq.~\eqref{eq:34} describes the range above this crossover scale. The interior result of Sec.~V.A and the boundary result of this section are therefore the two limits of a single crossover controlled by \(\delta\).

\subsection{Classification of boundary-pinned line shapes}
The leading-order result, Eq.~\eqref{eq:34}, holds for \(0 < \nu < 2\), where the Beta function in Eq.~\eqref{eq:35} is finite. The full behaviour as a function of \(|d|\) is summarised in Table~\ref{tab:V}.

\begin{table}[tb]
\caption{Line shape of a boundary-pinned saddle point as a function of \(|d|\) (Secs.~V.C--V.E). The principal branch is \(E < E_{VH}\) for positive and \(E > E_{VH}\) for negative radial curvature.}
\label{tab:V}
\begin{ruledtabular}
\begin{tabular}{p{4.4cm}p{5.4cm}p{5.6cm}}
Regime & Principal branch & Secondary branch \\
\hline
\(|d| \rightarrow \infty\) (\(\nu \rightarrow 0\)) & logarithmic divergence recovered & logarithmic \\
\(1 < |d| < \infty\) (\(0 < \nu < 1\)) & finite cusp maximum, exponent \(\nu/2\) & falls, \(\rho = \cos(\pi\nu/2) > 0\) \\
\(|d| = 1\) (\(\nu = 1\)) & cusp, exponent \(1/2\) & no \(|\delta E|^{1/2}\) term (\(\rho = 0\)) \\
\(1/2 < |d| < 1\) (\(1 < \nu < 2\)) & cusp, exponent \(\nu/2\) & rises (\(\rho < 0\)); \(g_{d}\) monotonic across \(E_{VH}\) \\
\(|d| = 1/2\) (\(\nu = 2\)) & linear term with logarithmic correction, \(\lambda\ln\lambda\) & logarithmic correction \\
\(|d| < 1/2\) (\(\nu > 2\)) & analytic linear term; subleading \(|E - E_{VH}|^{\nu/2}\) & analytic linear term; subleading term with relative amplitude \(\cos(\pi\nu/2)\), absent for odd \(\nu\) \\
\end{tabular}
\end{ruledtabular}
\end{table}

A single dimensionless parameter, \(|d|\), thus drives a continuous crossover from a logarithmic divergence, through a tunable finite cusp, to an analytic leading behaviour with a subleading cusp, at fixed Hamiltonian. The classification refers to the principal branch; the secondary branch is described in Sec.~V.E. To our knowledge, such a measure-driven softening of a van Hove singularity, as distinct from a Hamiltonian-driven Lifshitz transition, has not been discussed before.

\subsection{Secondary branch and the universal amplitude ratio}
We now derive the line shape on the secondary branch, which for positive radial curvature is the upper branch \(E > E_{VH}\) for a boundary-pinned saddle point (\(x_{VH} = 1\)), complementing the lower-branch result of Eq.~\eqref{eq:34}. The co-area integral on the upper branch is

\begin{equation}
g_{d}(E_{VH} + \delta E) = \frac{1}{2\pi^{2}\sqrt{\alpha\gamma}}(\frac{2}{k_{c}})^{\nu}\int_{\sqrt{\mu}}^{\Lambda}{\frac{s^{\nu}}{\sqrt{s^{2} - \mu}}ds},\mu = \frac{2\delta E}{\alpha} > 0,
\label{eq:36}
\end{equation}

where the lower limit arises because, for \(E > E_{VH}\), real solutions \(q_{y}\) of the energy condition require \(s \geq \sqrt{\mu}\). By contrast, the principal-branch integral of Eq.~\eqref{eq:32} starts at zero with denominator \(\sqrt{y^{2} + \lambda}\). Substituting \(u^{2} = s^{2} - \mu\) and expanding as \(\mu \rightarrow 0^{+}\) gives

\begin{equation}
g_{d}(E_{VH} + \delta E) - g_{d}(E_{VH}) = \frac{1}{2\pi^{2}\sqrt{\alpha\gamma}}(\frac{2}{k_{c}})^{\nu}(\frac{2}{\alpha})^{\nu/2}C_{\nu}\delta E^{\nu/2} + O(\delta E^{(\nu + 1)/2},\delta E),
\label{eq:37}
\end{equation}

where the amplitude coefficient is

\begin{equation}
C_{\nu} = \int_{0}^{\infty}{\lbrack(t^{2} + 1)^{(\nu - 1)/2} - t^{\nu - 1}\rbrack dt} = \frac{1}{2}B(\frac{1}{2}, - \frac{\nu}{2}),0 < \nu < 2.
\label{eq:38}
\end{equation}

The integral converges only for \(0 < \nu < 2\), and the closed form follows from the analytic continuation of the Beta integral, Eq.~\eqref{eq:15}. Writing the principal-branch amplitude as \({\widetilde{B}}_{\nu} = B(\frac{\nu + 1}{2},\frac{2 - \nu}{2})/(2\nu)\), so that \(K_{d}\) in Eq.~\eqref{eq:35} is proportional to \({\widetilde{B}}_{\nu}\), the ratio of the secondary to the principal amplitude follows from the reflection formula of the Gamma function:

\begin{equation}
\rho(\nu) \equiv \frac{g_{d}(E_{VH} + \delta E) - g_{d}(E_{VH})}{g_{d}(E_{VH} - \delta E) - g_{d}(E_{VH})} = - \frac{C_{\nu}}{{\widetilde{B}}_{\nu}} = \cos(\frac{\pi\nu}{2}),\delta E \rightarrow 0^{+},
\label{eq:39}
\end{equation}

written here for positive radial curvature. The sign of \(C_{\nu}\) determines the shape of the secondary branch:

(i) For \(0 < \nu < 1\) (\(|d| > 1\)): \(C_{\nu} < 0\) and \(0 < \rho < 1\). Both branches fall away from \(g_{d}(E_{VH})\), which is a cusp maximum; the secondary branch has the smaller amplitude.

(ii) For \(\nu = 1\) (\(|d| = 1\)): \(C_{\nu} = 0\). The leading cusp on the secondary branch vanishes, leaving an \(O(\delta E)\) approach to \(g_{d}(E_{VH})\), while the principal branch keeps the \(|\delta E|^{1/2}\) cusp of Eq.~\eqref{eq:34}. This maximal asymmetry occurs at \(d = - 1\).

(iii) For \(1 < \nu < 2\) (\(1/2 < |d| < 1\)): \(C_{\nu} > 0\) and \(\rho < 0\). The secondary branch rises above \(g_{d}(E_{VH})\) while the principal branch falls below it, so \(g_{d}\) is monotonic across \(E_{VH}\), with a two-sided cusp of exponent \(\nu/2\) and no extremum at \(E_{VH}\). For \(\nu > 1\) the suppression of states at the saddle point is strong enough that the region of k-space contributing just beyond \(E_{VH}\) on the secondary side carries more \(J_{d}\)-weighted phase space than the saddle point itself.

Both the common exponent and Eq.~\eqref{eq:39} are confirmed by exact integration of the square-lattice DOS (Figs.~\ref{fig:8}(c) and \ref{fig:8}(d)): for \(\nu = 1/2\) and 3/2 the lattice values of ρ are 0.7071 and -0.7046, compared with \(\cos(\pi/4) = 0.7071\) and \(\cos(3\pi/4) = - 0.7071\), and for \(\nu = 1\) the secondary branch has no \(|\delta E|^{1/2}\) term. The measured line shape therefore carries two independent pieces of information: the exponent \(\nu/2\) determines \(|d|\), and the amplitude ratio ρ provides an internal consistency check that does not require absolute calibration of the STS signal.

\subsection{Consequence for parameter identification}
Section~VI notes that \(d\) and \(\beta^{ij}\) are degenerate through their product in the boundary-calibration condition. Eq.~\eqref{eq:34} offers a way to break this degeneracy that does not depend on absolute STS amplitude calibration: the critical exponent of the measured line shape at a boundary-pinned van Hove point, \(\nu/2 = 1/\left( 2|d| \right)\), can be extracted directly from a log--log fit of \(g_{\exp}\left( E_{VH} \right) - g_{\exp}(E)\) versus \(\left| E - E_{VH} \right|\), independent of the overall normalization uncertainties that limit the amplitude-ratio method of Sec.~VI. This step is incorporated as step 3b in the identification protocol of Sec.~VIII.

\section{Anisotropy, strain and split van Hove peaks}
In anisotropic crystals or strained lattices~\cite{ref25,ref26}, symmetry-equivalent saddle points may become inequivalent. Let two saddle points \(\mathbf{k}_{1}\) and \(\mathbf{k}_{2}\) have energies \(E_{1}\) and \(E_{2}\). The corresponding singular contributions are approximately

\begin{equation}
g_{d}(E) \sim J_{d}\left( \mathbf{k}_{1} \right)A_{1}\ln\left| \frac{\Lambda_{1}}{E - E_{1}} \right| + J_{d}\left( \mathbf{k}_{2} \right)A_{2}\ln\left| \frac{\Lambda_{2}}{E - E_{2}} \right|.
\label{eq:40}
\end{equation}

The split-peak intensity ratio is therefore

\begin{equation}
\frac{I_{1}}{I_{2}} \simeq \frac{J_{d}\left( \mathbf{k}_{1} \right)}{J_{d}\left( \mathbf{k}_{2} \right)}\frac{A_{1}}{A_{2}},
\label{eq:41}
\end{equation}

where \(A_{i}\) contains the conventional curvature contribution from the Hessian of \(E\left( \mathbf{k} \right)\). If the curvature factors are independently estimated from the dispersion, the remaining asymmetry constrains the anisotropic measure.

This provides a practical way to break the degeneracy between \(d\) and \(\beta^{ij}\). The compact boundary condition often fixes only a product such as \(|d|\beta\). However, intensity ratios between inequivalent saddle points depend on the relative values of \(J_{d}\left( \mathbf{k}_{i} \right)\), not only on the scalar cutoff. Consequently, strain-induced VHS splitting turns the d-deformed measure into a measurable anisotropic object.

\begin{figure}[tb]
\centering
\includegraphics[width=\linewidth]{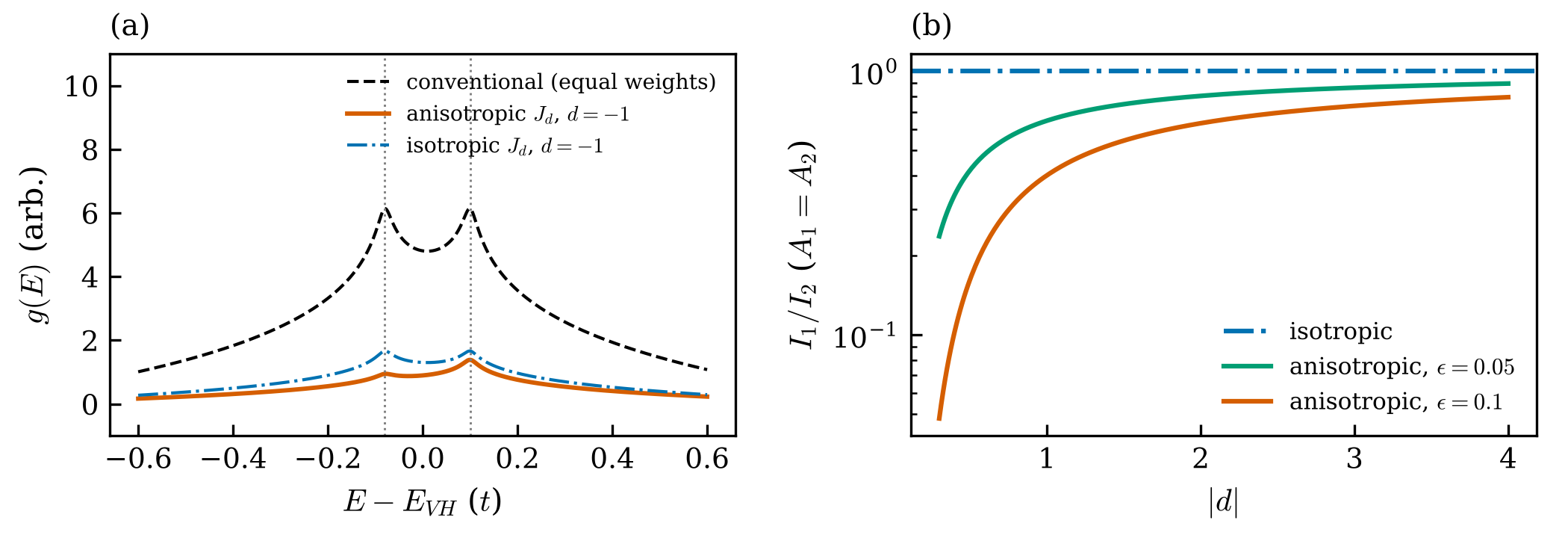}
\caption{Strain-split van Hove peaks (schematic, logarithmic peaks broadened by \(\eta = 0.012t\)). (a) Two inequivalent saddle points at \(E_{1}\) and \(E_{2}\), both at \(|\mathbf{k}| = 0.9k_{c}\); with a tensorial measure of anisotropy ϵ=0.1, Eq.~\eqref{eq:42}, they receive different weights \(J_{d}(\mathbf{k}_{1}) \neq J_{d}(\mathbf{k}_{2})\), whereas an isotropic measure weights them equally. (b) Intensity ratio \(I_{1}/I_{2}\), Eq.~\eqref{eq:43}, versus \(|d|\) for \(A_{1} = A_{2}\): constant for the isotropic measure and \(|d|\)-dependent for the anisotropic one.}
\label{fig:9}
\end{figure}

For a tensorial deformation (Fig.~\ref{fig:9}),

\begin{equation}
J_{d}\left( \mathbf{k} \right) = \left\lbrack 1 - |d|\,\mathbf{k}^{T}\mathbf{Bk} \right\rbrack^{1/|d|},
\label{eq:42}
\end{equation}

one obtains

\begin{equation}
\frac{J_{d}\left( \mathbf{k}_{1} \right)}{J_{d}\left( \mathbf{k}_{2} \right)} = \left\lbrack \frac{1 - |d|\,\mathbf{k}_{1}^{T}\mathbf{B}\mathbf{k}_{1}}{1 - |d|\,\mathbf{k}_{2}^{T}\mathbf{B}\mathbf{k}_{2}} \right\rbrack^{1/|d|}.
\label{eq:43}
\end{equation}

Equation~\eqref{eq:43} thus turns the parameter degeneracy into a concrete experimental strategy.

\section{Square lattice and graphene benchmarks}
\subsection{Square lattice}
For a nearest-neighbor square lattice,

\begin{equation}
E\left( \mathbf{k} \right) = - 2t\left\lbrack \cos\left( k_{x}a \right) + \cos\left( k_{y}a \right) \right\rbrack,
\label{eq:44}
\end{equation}

the conventional VHS occurs at \((\pi/a,0)\) and \((0,\pi/a)\). We use the isotropic measure with \(k_{c} = \pi/a\), whose support is the disc inscribed in the square zone: the X points lie on the boundary of the support, while the zone corners, which host the band edges \(E = \pm 4t\), lie outside it and do not contribute to \(g_{d}\). The square lattice therefore tests the boundary-pinned line shape of Sec.~V.C directly (Fig.~\ref{fig:8}): the VHS energy is unchanged, \(g_{d}(E_{VH})\) is finite, and both branches follow \(|E - E_{VH}|^{\nu/2}\) with the amplitude ratio of Eq.~\eqref{eq:39}. Because the isotropic support truncates the zone corners, energy shells tangent to the support circle produce additional weak non-analytic features (near \(E \approx 2.4t\) in Fig.~\ref{fig:8}(a)); they are specific to the isotropic support, are absent for the lattice-periodic measure of Sec.~III, and are unrelated to the saddle point.

This case serves as an analytic illustration rather than a realistic material model: the deformation leaves the saddle-point energy unchanged but changes the analytic form of the singularity.

\subsection{Graphene}
For graphene, the nearest-neighbor tight-binding dispersion~\cite{ref4,ref6,ref27} is

\begin{equation}
E_{\pm}\left( \mathbf{k} \right) = \pm t\sqrt{1 + 4\cos\left( \frac{\sqrt{3}k_{y}a}{2} \right)\cos\left( \frac{k_{x}a}{2} \right) + 4\cos^{2}\left( \frac{k_{x}a}{2} \right)}.
\label{eq:45}
\end{equation}

\begin{figure}[tb]
\centering
\includegraphics[width=\linewidth]{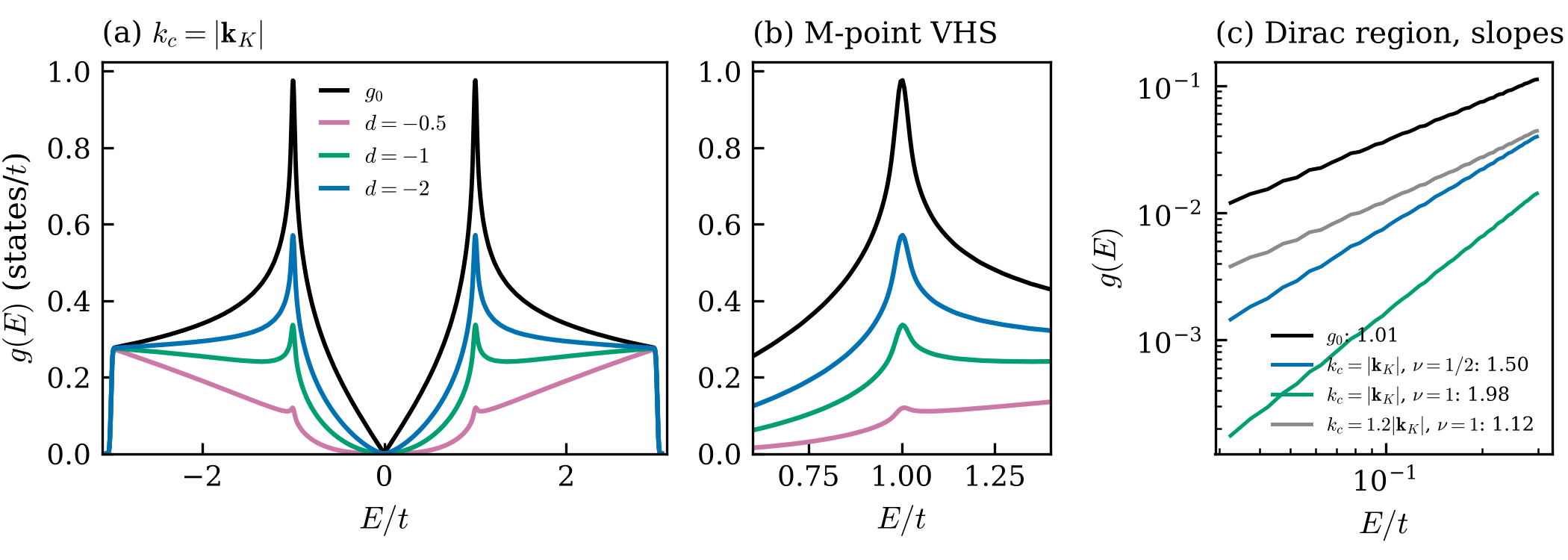}
\caption{Graphene with the d-deformed measure (BZ sampled with \(2400^{2}\) k points). (a) \(g_{0}(E)\) and \(g_{d}(E)\) for \(k_{c} = |\mathbf{k}_{K}|\) and \(d = - 0.5\), \(- 1\) and \(- 2\) (Gaussian broadening 0.012t); the M-point VHS at \(E = \pm t\) (\(x_{M} = \sqrt{3}/2\), interior regime) keeps its energy and is rescaled. (b) Zoom on the M-point VHS. (c) Dirac region without broadening, log--log: fitted slopes (legend) are 1 for \(g_{0}\), \(1 + \nu\) for \(k_{c} = |\mathbf{k}_{K}|\) (the Dirac points lie on the support boundary) and ≈1.1 for \(k_{c} = 1.2|\mathbf{k}_{K}|\), where the linear Dirac DOS is reduced by \(J_{d}(x_{K})\) and \(J_{d}\) varies slightly over the Dirac contours in the fit window \(0.03t < E < 0.3t\).}
\label{fig:10}
\end{figure}

Here t is the nearest-neighbour hopping and \(a = 2.46\) Å is the hexagonal lattice constant (\(|\mathbf{a}_{1}| = |\mathbf{a}_{2}| = \sqrt{3}a_{cc}\), with \(a_{cc} \approx 1.42\) Å; Table~\ref{tab:VI}). The Dirac points K and K′ lie at \(|\mathbf{k}_{K}| = 4\pi/(3a)\) and the saddle points M at \(|\mathbf{k}_{M}| = 2\pi/(\sqrt{3}a)\), so the calibration of \(k_{c}\) involves a choice (Fig.~\ref{fig:2}). If \(k_{c} = |\mathbf{k}_{M}|\), the M points are boundary-pinned (Sec.~V.C), but the Dirac points lie at \(x_{K} = 2\sqrt{3}/3 \approx 1.155\), outside the support, which removes the Dirac cones and is physically unacceptable. If \(k_{c} = |\mathbf{k}_{K}|\), the M point is interior (\(x_{M} = \sqrt{3}/2 \approx 0.866\), Sec.~V.A) and its logarithmic VHS is rescaled by \(J_{d}(x_{M})\), but the Dirac points are pinned to the support boundary. Since \(J_{d}\) vanishes as the ν-th power of the distance to that boundary, the shell average on small Dirac contours scales as \(\langle J_{d}\rangle_{E} \propto |E|^{\nu}\), and \(g_{d}(E) \propto |E|^{1 + \nu}\) near the Dirac energy (Fig.~\ref{fig:10}(c)). Because the linear Dirac DOS of graphene is well established experimentally, this calibration is excluded unless ν is small. For \(k_{c} > |\mathbf{k}_{K}|\) the whole zone is interior and the Dirac DOS stays linear, \(g_{d}(E) \simeq J_{d}(x_{K})g_{0}(E)\) near \(E = 0\). The constant reduction factor \(J_{d}(x_{K}) = (1 - x_{K}^{2})^{1/|d|}\) of the Dirac slope is a falsifiable prediction, independent of the VHS amplitude.

\begin{table}[tb]
\caption{Graphene notation used in Sec.~VII.B.}
\label{tab:VI}
\begin{ruledtabular}
\begin{tabular}{lll}
Symbol & Meaning & Value \\
\hline
\(a\) & lattice constant, \(|\mathbf{a}_{1}| = |\mathbf{a}_{2}|\) & 2.46~\AA \\
\(a_{cc}\) & C--C bond length, \(a = \sqrt{3}a_{cc}\) & 1.42~\AA \\
\(|\mathbf{k}_{K}|\) & \(\Gamma\)--K distance & \(4\pi/(3a) \approx 1.70\)~\AA\(^{-1}\) \\
\(|\mathbf{k}_{M}|\) & \(\Gamma\)--M distance & \(2\pi/(\sqrt{3}a) \approx 1.47\)~\AA\(^{-1}\) \\
\(x_{K}\) & \(|\mathbf{k}_{K}|/|\mathbf{k}_{M}|\) (for \(k_{c} = |\mathbf{k}_{M}|\)) & \(2\sqrt{3}/3 \approx 1.155\) \\
\(x_{M}\) & \(|\mathbf{k}_{M}|/|\mathbf{k}_{K}|\) (for \(k_{c} = |\mathbf{k}_{K}|\)) & \(\sqrt{3}/2 \approx 0.866\) \\
\end{tabular}
\end{ruledtabular}
\end{table}

Figure~\ref{fig:10}(a) shows

\begin{equation}
g_{d}(E) = \sum_{s = \pm}^{}{\int_{BZ}^{}\frac{d^{2}k}{(2\pi)^{2}}}J_{d}\left( \mathbf{k} \right)\delta\left\lbrack E - E_{s}\left( \mathbf{k} \right) \right\rbrack
\label{eq:46}
\end{equation}

for \(d = - 0.5\), \(- 1\) and \(- 2\) with \(k_{c} = |\mathbf{k}_{K}|\), together with the conventional DOS. These curves are predictions of the model, not fits to experimental data.

For interior saddle points the calculation predicts a rescaling of the VHS weight by \(J_{d}(x_{VH})\), which decreases as the saddle point approaches the compact-support boundary; at the boundary the singularity changes form (Sec.~V.C). The size of these effects depends on the calibration of \(J_{d}\), on the tensor \(\beta^{ij}\) and on the experimental broadening. The purpose of the benchmark is therefore not to claim a universal numerical value but to identify trends that distinguish a deformed measure from a change of the Hamiltonian.

\section{Experimental observables and parameter identification}
The safest experimental route is based on local tunneling spectroscopy. In the Tersoff-Hamann approximation, scanning tunneling spectroscopy is directly related to the local density of states, although surface effects, tip geometry and many-body broadening must be considered~\cite{ref28,ref29}. Therefore, STS is the primary proposed probe of \(g_{d}(E)\). Tunnelling itself weights Bloch states with large parallel momentum less strongly, because their vacuum decay constant \(\kappa = (\kappa_{0}^{2} + k_{\parallel}^{2})^{1/2}\) is larger~\cite{ref28}. This physical, Gaussian-like momentum weight must be modelled before any residual weight is attributed to \(J_{d}\).

\textit{A microscopic realisation with integer exponent.} The structure of Eq.~\eqref{eq:24} is realised exactly by the local density of states measured at a fixed tip position \(\mathbf{r}_{0}\). In the Tersoff--Hamann approximation~\cite{ref28}, \(\rho(\mathbf{r}_{0}, E) = \sum_{n}\int d^{D}k/(2\pi)^{D}\, |\psi_{n\mathbf{k}}(\mathbf{r}_{0})|^{2}\, \delta[E - E_{n}(\mathbf{k})]\), which is Eq.~\eqref{eq:24} with \(J(\mathbf{k})\) replaced by \(A_{c}|\psi_{n\mathbf{k}}(\mathbf{r}_{0})|^{2}\), where \(A_{c}\) is the unit-cell area. Averaged over the unit cell this weight equals one, so the state-counting sum rule is restored automatically. If \(\mathbf{r}_{0}\) lies on a mirror line under which the Bloch state at a zone-boundary saddle point is odd, \(\psi_{\mathbf{k}}(\mathbf{r}_{0})\) vanishes linearly in the distance to the zone boundary and the weight vanishes as \(s^{2}\), i.e.\ \(\nu = 2\). For a single s-like band on the square lattice, the state at \(X = (\pi/a,\ 0)\) is odd under the mirror \(x \rightarrow a - x\) and therefore vanishes on that mirror line, which contains the hollow site; in the nearest-neighbour approximation the hollow-site weight is \(16|w|^{2}\cos^{2}(k_{x}a/2)\cos^{2}(k_{y}a/2)\), which is the lattice-periodic measure of Sec.~III with \(\nu = 2\). The van Hove line shape at that site then belongs to the marginal case \(\nu = 2\) of Table~\ref{tab:V}.

Exact integration for the nearest-neighbour s band confirms this case. At the on-top site the X-point singularity is logarithmic, with coefficient \(1/(2\pi^{2}t)\). At the hollow site \(g(E_{VH}) = 1/(\pi^{2}t)\) is finite, and the approach is \(g(E) - g\left( E_{VH} \right) \simeq E\ \ln|E/t|/(4\pi^{2}t^{2})\  + \ O(E)\) on both sides (fitted coefficients 0.025331 and −0.025330 for \(10^{- 7}t \leq \ \left| E - E_{VH} \right| \leq 10^{- 4}t\), against \(1/(4\pi^{2}) = 0.025330\)), with branch ratio \(\rho = -1.0000 = \cos\pi\). The coefficient includes both half-neighbourhoods of \(X\) and of \(Y\) (Sec.~III). Within this model the relative line shape \(\lbrack g(E) - g(E_{VH})\rbrack/g(E_{VH})\) involves no free parameter.

This gives a test that does not involve the d-deformed uncertainty relation: in the same sample and band, the van Hove feature should be logarithmic at on-top sites and finite at hollow sites, approached as \(\lambda\ln\lambda\) (Table~\ref{tab:V}). Wannier-function tails~\cite{ref30} and the \(k_{\parallel}\) filter modify the amplitudes but not the symmetry-enforced zero, provided the tip orbital is even under the mirror (\(s\), \(p_{z}\) or \(d_{z^{2}}\)). The mechanism fixes ν to even integers; non-integer ν, as produced by \(J_{d}\) for generic \(d\), remains a phenomenological extension.

Angle-resolved photoemission spectroscopy should be used more carefully. The measured ARPES intensity has the schematic form

\begin{equation}
I\left( \mathbf{k},\omega \right) \propto \left| M_{fi}\left( \mathbf{k},\nu,\mathbf{A} \right) \right|^{2}f(\omega)A\left( \mathbf{k},\omega \right),
\label{eq:47}
\end{equation}

where \(M_{fi}\) is a matrix element that depends on photon energy, polarization and final-state effects, \(f(\omega)\) is the Fermi function, and \(A(\mathbf{k},\omega) = -\pi^{-1}\operatorname{Im}G^{R}(\mathbf{k},\omega)\) is the single-particle spectral function~\cite{ref17}, with \(G^{R}\) the retarded single-particle Green function; in the non-interacting limit \(A_{n}(\mathbf{k},\omega) = \delta\lbrack\omega - E_{n}(\mathbf{k})\rbrack\). The ARPES intensity is therefore not simply proportional to \(J_{d}(\mathbf{k})\), and the appropriate experimental formulation is the following.

In ARPES, \(J_{d}(k)\) should be interpreted as a possible additional contribution to the momentum-dependent spectral weight, after matrix-element effects, polarization dependence, and final-state corrections have been modeled or normalized out. In the present work, ARPES is used primarily to determine \(E(k)\), saddle-point positions, and strain-induced splitting, while STS provides the more direct DOS constraint.

A parameter-identification protocol can then be stated as follows.

\begin{enumerate}
\item[1.] Determine \(E_{n}(\mathbf{k})\) from tight-binding, DFT or ARPES.
\item[2.] Compute \(g_{0}(E)\) and identify critical points \(\mathbf{k}_{VH}\).
\item[3.] Measure or compile STS spectra and extract broadened VHS amplitudes.
\item[3b.] At a boundary-pinned VHS (\(x_{VH} = 1\)), extract the exponent \(\nu/2 = 1/(2|d|)\) from log--log plots of \(|g_{\exp}(E) - g_{\exp}(E_{VH})|\) versus \(|E - E_{VH}|\) on both sides of \(E_{VH}\) [Eq.~\eqref{eq:34}, Sec.~V.F], and check the amplitude ratio against Eq.~\eqref{eq:39}. This determines \(|d|\) independently of the absolute STS calibration, before the global fit of step 4.
\item[4.] Fit the deformation parameters by minimizing
\[\chi^{2}( d,\mathbf{B},\Gamma) = \sum_{m}\frac{\left[ g_{\exp}( E_{m}) - g_{d}( E_{m};d,\mathbf{B},\Gamma) \right]^{2}}{\sigma_{m}^{2}},\]
where \(\Gamma\) is a phenomenological broadening.
\item[5.] Use ARPES-derived saddle-point positions and strain splitting to constrain \(\mathbf{B}\) independently.
\item[6.] Test whether the same parameter set explains multiple VHS amplitudes and multiple crystallographic directions.
\end{enumerate}

This protocol directly addresses the question of whether \(d\) and \(\beta\) are separately identifiable.

\section{Limitations and outlook}
The model is intentionally limited. It does not claim that the microscopic commutation relations of electrons in crystals are fundamentally modified at the Planck scale. It does not replace Bloch theory, and it does not remove the need for matrix-element analysis in ARPES. It also does not include, in its present form, many-body self-energies, disorder, finite-temperature broadening, phonons, excitonic effects or surface reconstruction. Nor is the measure derived from the microscopic dynamics of Bloch electrons: it is an effective ansatz. A microscopic realization exists only for even integer ν, through the local density of states at symmetry-selected tip positions (Sec.~VIII); for non-integer ν, as produced by \(J_{d}\) at generic \(d\), the measure remains phenomenological.

These limitations are not weaknesses of the central idea; they define its domain of validity. The present framework should be understood as an effective spectral-measure theory. It is designed to answer a specific question: can reciprocal-space confinement be encoded as a smooth or compact deformation of the state-counting measure while leaving the Hamiltonian intact?

Several extensions are natural. First, the factorization formula can be generalized to interacting systems by replacing the delta function with the spectral function,

\begin{equation}
g_{d}(E) = \sum_{n}^{}{\int_{BZ}^{}\frac{d^{D}k}{(2\pi)^{D}}}J_{d}\left( \mathbf{k} \right)A_{n}\left( \mathbf{k},E \right).
\label{eq:48}
\end{equation}

In Eq.~\eqref{eq:48}, \(A_{n}(\mathbf{k},E) = -\pi^{-1}\operatorname{Im}G_{n}^{R}(\mathbf{k},E)\) is the single-particle spectral function for band n, where \(G_{n}^{R}\) is the retarded Green function. In the non-interacting limit, \(A_{n}(k,\ E) = \delta(E - E_{n}(k))\), and Eq.~\eqref{eq:48} reduces to the standard DOS of Eq.~\eqref{eq:2}. The spectral function satisfies the sum rule \(\ \int_{- \infty}^{+ \infty}{A_{n}(k,\ \omega)\ d\omega} = 1\) for all \(k\), so that \(\int g_{d}(E)\, dE = N_{d}\) and the state-counting discussion of Sec.~III applies unchanged.

The measure factor \(J_{d}(\mathbf{k})\) and the spectral function \(A_{n}(\mathbf{k},E)\) modify the DOS through physically distinct mechanisms. \(J_{d}(\mathbf{k})\) is kinematic and energy-independent: it reweights the k-space integration measure, so that \(g_{d}(E)/g_{0}(E) = \langle J_{d}\rangle_{E}\) depends on energy only through the geometry of the constant-energy shells and can be computed from the dispersion alone. By contrast, the self-energy \(\Sigma(\mathbf{k},\omega)\) encoded in \(A_{n}(\mathbf{k},E)\) is dynamical and produces frequency-dependent line-shape distortions, quasiparticle broadening and transfer of spectral weight between coherent and incoherent parts of the spectrum~\cite{ref18}. This suggests a practical diagnostic. If \(g_{\exp}(E)/g_{0}(E)\) follows the shell average \(\langle J_{d}\rangle_{E}\) computed from the known dispersion over a wide energy window, the dominant effect is measure-driven. If it shows deviations whose energy dependence tracks \(\operatorname{Im}\Sigma\), self-energy corrections must be modelled explicitly before \(J_{d}\) can be extracted.

Second, disorder and finite temperature can be included through standard broadenings. Third, tensorial \(\beta^{ij}\) can be linked to strain, moire deformation fields or anisotropic effective metrics. Fourth, the compact-support boundary can be generalized beyond ellipsoids to match exact Wigner-Seitz Brillouin-zone geometry.

The broader implication is methodological. The paper proposes a shift from Hamiltonian-only band deformation to Hamiltonian-plus-measure spectral geometry. This shift is modest enough to be compatible with conventional condensed-matter theory, but broad enough to generate new questions: which spectral anomalies are due to dispersion, which are due to matrix elements, and which could be encoded as changes in the reciprocal-space measure?

\section{Conclusions}
We have formulated Brillouin-zone confinement as a compact-support deformation of the state-counting measure in reciprocal space, generated by a d-deformed uncertainty relation. The negative-d sector naturally produces compact support that can be calibrated to Brillouin-zone boundaries. The deformation is not presented as a Planck-scale effect in solids but as an effective, phenomenological and geometrically controlled measure.

The organising identity is

\begin{equation}
g_{d}(E) = \langle J_{d}\rangle_{E}g_{0}(E),
\label{eq:49}
\end{equation}

which separates dispersion from state-counting measure. Van Hove singularity energies are fixed by \(E(\mathbf{k})\). At interior saddle points the measure rescales the singular amplitude by \(J_{d}(\mathbf{k}_{VH})\). At saddle points pinned to the compact-support boundary, an alignment that is symmetry-protected at zone-boundary points such as X once \(k_{c}\) is calibrated to them, it replaces the logarithmic divergence by a finite value approached through a cusp \(|E - E_{VH}|^{\nu/2}\), with the universal branch-amplitude ratio \(\rho = \cos(\pi\nu/2)\). For \(\nu > 2\) the cusp becomes subleading to an analytic term. These results depend only on the power-law zero of the measure at the boundary and were confirmed by exact lattice integration. For integer \(\nu = 2\) the measure is realised microscopically by the local density of states at hollow sites, which predicts a finite van Hove feature with an \(E\ln{|E|}\) approach at hollow sites and a logarithmic one at on-top sites of the same sample. Together with strain-split VHS intensities, which give access to the anisotropic tensor \(\beta^{ij}\), they provide a protocol for identifying the deformation parameters from tunnelling spectra.

This formulation keeps the connection between deformed uncertainty relations, compact reciprocal-space support and Brillouin-zone confinement, while aligning the physical interpretation with condensed-matter conventions. It provides a baseline for investigating reciprocal-space measure engineering as a link between generalized uncertainty structures, deformed statistical measures and spectral observables in crystalline systems.

\end{document}